%% file: main.tex
\documentclass[10pt]{article}
\usepackage[a4paper,margin=2.2cm]{geometry}
\usepackage[T1]{fontenc}
\usepackage{lmodern}
\usepackage{amsmath,amssymb,booktabs,graphicx,caption,array,longtable}
\usepackage{flafter}
\usepackage{float}
\usepackage{microtype}
\usepackage[hidelinks,
  pdftitle={Scale recovery and physical task fidelity in flow-field reconstruction from sparse observations},
  pdfauthor={Yuran Wang, Lijie Ji, Jialiang Lu, Jean-Philippe Argaud, Zhenli Xu, Helin Gong},
  pdfkeywords={sparse observations, flow-field reconstruction, proper orthogonal decomposition, task error, wavelet decomposition}
]{hyperref}
\usepackage[numbers,sort&compress]{natbib}
\makeatletter
\renewcommand\section{\@startsection{section}{1}{\z@}%
  {2.0ex \@plus .5ex \@minus .2ex}{1.0ex}{\large\bfseries}}
\renewcommand\subsection{\@startsection{subsection}{2}{\z@}%
  {1.5ex \@plus .5ex \@minus .2ex}{0.7ex}{\normalsize\bfseries}}
\makeatother
\newcommand{\GER}{\mathrm{GER}}
\newcommand{\Sfull}{S_{\mathrm{full}}}

\newcommand{\norm}[1]{\left\lVert #1\right\rVert_2}
\newcommand{\figdir}{figures/}

\title{Scale recovery and physical task fidelity in flow-field reconstruction from sparse observations}
\author{
Yuran Wang\textsuperscript{1,$\dagger$},
Lijie Ji\textsuperscript{2,$\dagger$},
Jialiang Lu\textsuperscript{1},
Jean-Philippe Argaud\textsuperscript{3},\\
Zhenli Xu\textsuperscript{4,*},
Helin Gong\textsuperscript{1,*}\\[3pt]
\small \textsuperscript{1}SJTU Paris Elite Institute of Technology, Shanghai Jiao Tong University, Shanghai 200240, China\\
\small \textsuperscript{2}Department of Mathematics, Shanghai University, Shanghai 200444, China\\
\small \textsuperscript{3}EDF R\&D, EDF Lab Paris-Saclay, Palaiseau 91120, France\\
\small \textsuperscript{4}School of Mathematical Sciences, Shanghai Jiao Tong University, Shanghai 200240, China\\[3pt]
\small \textsuperscript{$\dagger$}These authors contributed equally to this work.\\
\small \textsuperscript{*}Corresponding authors: Helin Gong (\texttt{gonghelin@sjtu.edu.cn}), Zhenli Xu (\texttt{xuzl@sjtu.edu.cn})
}
\date{}

\begin{document}
\maketitle
\begin{abstract}
Small global errors in flow fields reconstructed from sparse observations can accompany substantial errors in computed physical quantities. We present a bandwise analysis based on a common orthogonal wavelet decomposition to determine which scales are needed to evaluate a physical quantity and how retaining those scales changes its error in a given reconstruction. Truncations of the reference field identify the scales required to meet a prescribed tolerance. Exact proper orthogonal decomposition (POD) projections distinguish the scales representable in the reduced space from those recovered from sparse observations. In a radial dam break, both water-depth integrals typically meet the tolerance with the coarsest band alone. In a cylinder wake, the median requirement ranges from two bands for velocity deficit to all five bands for the enstrophy surrogate. For velocity deficit, adding the fourth band reduces the reference-field task risk and increases the reconstructed-field task risk by approximately $17\%$ relative to retaining three bands in a noise-free multilayer perceptron reconstruction with 50 sensors. The increase persists when the added band is taken directly from the reference field, because its contribution reinforces the task residual at coarser scales. These results show that the scale requirements identified from reference fields provide a basis for band selection, and that the benefit of retaining a band depends on how its contribution interacts with the error already present in the reconstruction.
\end{abstract}


\section{Introduction}
Reconstructing flow fields from sparse observations provides spatial information beyond the measurement locations. In many applications, the reconstructed field is also used to compute physical quantities such as flux and circulation. A small global field error can accompany a large error in a computed quantity. This matters whenever a reconstruction is used to estimate a quantity whose accuracy must meet a prescribed tolerance.

Reduced-order approaches to sparse flow reconstruction involve three choices: how to represent the flow, where to place the sensors, and how to estimate the reduced coefficients from the measurements. Proper orthogonal decomposition (POD) provides an energy-ranked basis for representing coherent flow structures \citep{sirovich1987,berkooz1993,taira2017}. Sensor placement determines which features of the flow are observed, and low-rank structure can guide the selection of informative measurement locations \citep{manohar2018}. Given the measurements, Gappy POD estimates the modal coefficients by fitting the reduced representation to the observed values \citep{everson1995,willcox2006}. Data-driven estimators can also learn the mapping from measurements to reduced coefficients, as in the ridge regression and multilayer perceptron (MLP) estimators used in this study. Related approaches include the parameterized-background data-weak (PBDW) method, which augments a reduced background with observation-based corrections \citep{maday2015,maday2019}, and optimal recovery, which relates reconstruction accuracy to approximation capacity and observation stability \citep{binev2017,cohen2020,gong2021}. A complementary line of work learns mappings directly from incomplete or noisy observations to the full field, using convolutional, attention-based, interpolation-based, and generative models \citep{fukami2021,gong2024,santos2023,fan2025,mo2025,li2024noise,zhuang2025}.

Flow fields contain structures over a range of spatial scales \citep{farge1992,schneider2010}, and reconstructions with similar global field errors can differ substantially in their accuracy at individual scales. Wavelet multiresolution analysis separates spatial scales while preserving the localization of flow structures \citep{mallat1989,daubechies1992,farge1992,schneider2010}. Related modal approaches, including multiresolution POD and spectral POD, characterize flow fluctuations in terms of frequency \citep{mendez2019,towne2018}. Early machine-learning studies on flow super-resolution recovered fine-scale structures in cylinder wakes and turbulent flows from coarsened data \citep{fukami2019,fukami2021sr}, and subsequent work surveyed these developments \citep{fukami2023survey}. For reconstruction from sparse observations, a frequency-decomposed reduced-order framework has been used to recover multiscale flow fields \citep{wang2026}. A coarse-to-fine approach first estimates the coarse field and then generates finer details using an autoencoder--diffusion cascade \citep{yi2026}. Generative models have also been applied to turbulent-flow super-resolution and to flow reconstruction from sparse measurements \citep{oommen2026}. When a reconstructed field is used to compute a physical quantity, a further question is how retaining the recovered fine-scale structures affects the accuracy of that quantity.

How a spatial scale affects a physical quantity depends on the operations used to compute that quantity. Integration can cancel contributions of opposite sign, while differentiation can amplify small-scale variations. Nonlinear operations can also couple contributions from different scales. In reduced-order modelling, goal-oriented approaches use output-error estimates to guide reduced-space construction, adaptive refinement, and snapshot selection \citep{carlberg2015,blais2025,biondic2025}. In sparse flow reconstruction, the same physical quantity can be evaluated on the reference field and on a field estimated from limited measurements. This comparison motivates two questions. First, which spatial scales of the complete reference field must be retained to compute a given physical quantity within a prescribed tolerance? Second, how does the error in that quantity change as successively finer scales of the same reconstructed field are retained?

We develop a scale-by-scale analysis that links the spatial detail required by a physical quantity to the detail recoverable from sparse observations and its effect on task risk. A common orthogonal wavelet decomposition provides the basis for this analysis. Successive truncations of the reference field identify the scales required to meet a prescribed task tolerance. Exact POD projections establish how well these scales are represented in the reduced space, and reconstructions across sensor counts, noise levels, and estimators show how accurately they are recovered from sparse measurements. By adding one band at a time to the same reconstructed field, we quantify how the contribution of each added band interacts with the task error already present at coarser scales. At every level, the task risks for the reference and reconstructed fields are evaluated against the quantity computed from the complete reference field. We study four quantities involving integration, differentiation, and nonlinear operations in a two-dimensional cylinder wake, together with two water-depth integrals in a radial dam break as a complementary scalar-field test. The dam-break integrals typically meet the prescribed tolerance with the coarsest band, whereas the wake quantities require finer scales. For the cylinder-wake velocity deficit, adding one finer band reduces the task risk for the reference field and increases it by approximately 17\% for the MLP reconstruction examined. The increase persists when the added band is taken directly from the reference field and the coarser reconstructed bands are kept unchanged. In this case, even the exact band reinforces the task error already present at coarser scales.

The remainder of this paper is organized as follows. Section~2 formulates the sparse reconstruction problem and defines the physical quantities and evaluation criteria. Section~3 examines the scale requirements of these quantities and the representation of those scales in the POD space. Section~4 evaluates scale recovery under different measurement conditions and on temporally held-out data. Section~5 assesses how retaining recovered scales changes the task risk, and Section~6 summarizes the findings. The supplementary material provides the experimental settings and supporting analyses.

\section{Problem formulation and methodology}

\subsection{Sparse flow reconstruction}
\label{sec:sparseRec}
Let $\boldsymbol{q}\in\mathbb R^N$ denote the discrete flow state at a given time. Measurements at $M$ sensor locations are represented by $\boldsymbol{y}\in\mathbb R^{n_M}$, where $n_M$ is the total number of scalar measurements. The observation and reconstruction models are
\begin{equation}
\boldsymbol{y}=C_M\boldsymbol{q}+\boldsymbol{\varepsilon},\qquad
\widehat{\boldsymbol{q}}=\mathcal R_M(\boldsymbol{y}).
\label{eq:obs}
\end{equation}
Here $C_M\in\mathbb R^{n_M\times N}$ selects the observed entries, $\boldsymbol{\varepsilon}\in\mathbb R^{n_M}$ is the observation noise, and $\mathcal R_M:\mathbb R^{n_M}\to\mathbb R^N$ is the reconstruction map. Each snapshot is reconstructed from measurements taken at the same time instant. Given a scalar functional $J:\mathbb R^N\to\mathbb R$, we estimate the physical quantity $J(\boldsymbol{q})$ by $J(\widehat{\boldsymbol{q}})$.

\begin{figure}[htbp!]
\centering
\includegraphics[width=\linewidth]{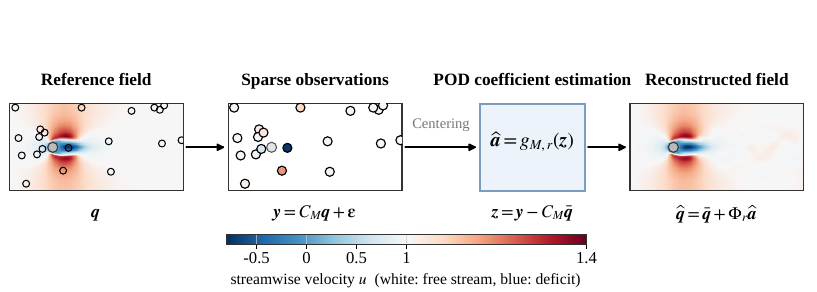}
\caption{POD-based flow reconstruction from sparse observations.}
\label{fig:F-01}
\end{figure}

We construct a reduced representation by POD \citep{lassila2014}. Let $\bar{\boldsymbol{q}}$ be the mean of the snapshots used to construct the basis, and let $\Phi_r\in\mathbb R^{N\times r}$ be the basis matrix whose columns are the first $r$ POD modes, so that $\Phi_r^\top\Phi_r=I_r$. For a complete reference snapshot, the exact coefficients $\boldsymbol{a}$, the affine POD projection $\boldsymbol{q}_r$, and the projection residual $\boldsymbol{e}_r$ are defined by
\[
\boldsymbol{a}=\Phi_r^\top(\boldsymbol{q}-\bar{\boldsymbol{q}}),\qquad
\boldsymbol{q}_r=\bar{\boldsymbol{q}}+\Phi_r\boldsymbol{a},\qquad
\boldsymbol{e}_r=\boldsymbol{q}-\boldsymbol{q}_r.
\]
Substituting $\boldsymbol{q}=\boldsymbol{q}_r+\boldsymbol{e}_r$ into \eqref{eq:obs} gives the centered observation model
\begin{equation}
\boldsymbol{z}:=\boldsymbol{y}-C_M\bar{\boldsymbol{q}}
=A_{M,r}\boldsymbol{a}+C_M\boldsymbol{e}_r+\boldsymbol{\varepsilon},\qquad
A_{M,r}:=C_M\Phi_r.
\label{eq:pod}
\end{equation}
The three terms on the right are the measured contributions of the retained POD modes, the projection residual, and the observation noise. For a coefficient estimator $g_{M,r}:\mathbb R^{n_M}\to\mathbb R^r$, the reconstruction is $\widehat{\boldsymbol{a}}=g_{M,r}(\boldsymbol{z})$ and $\widehat{\boldsymbol{q}}=\bar{\boldsymbol{q}}+\Phi_r\widehat{\boldsymbol{a}}$. Because $\Phi_r^\top\boldsymbol{e}_r=0$, the global field error satisfies
\[
\boldsymbol{q}-\widehat{\boldsymbol{q}}
=\boldsymbol{e}_r+\Phi_r(\boldsymbol{a}-\widehat{\boldsymbol{a}}),\qquad
\norm{\boldsymbol{q}-\widehat{\boldsymbol{q}}}^2
=\norm{\boldsymbol{e}_r}^2+\norm{\boldsymbol{a}-\widehat{\boldsymbol{a}}}^2.
\]
Here and below, $\norm{\cdot}$ denotes the Euclidean norm. This identity separates the squared POD representation error from the squared error induced by estimating the POD coefficients.
Figure~\ref{fig:F-01} summarizes the reconstruction procedure.

The reconstruction methods differ in how they estimate the POD coefficients $\widehat{\boldsymbol{a}}=g_{M,r}(\boldsymbol{z})$ from the centered measurements $\boldsymbol{z}$. Gappy POD estimates the coefficients of each snapshot by solving the least-squares problem
\[
\min_{\boldsymbol{a}\in\mathbb R^r}
\norm{A_{M,r}\boldsymbol{a}-\boldsymbol{z}}^2.
\]
Its minimum-norm solution is $\widehat{\boldsymbol{a}}_{\rm gap}=A_{M,r}^{\dagger}\boldsymbol{z}$, where $A_{M,r}^{\dagger}$ denotes the Moore--Penrose pseudoinverse of the reduced observation matrix $A_{M,r}$. The regression-based estimators learn $g_{M,r}$ from $n_{\rm tr}$ training pairs $(\boldsymbol{z}_\ell,\boldsymbol{a}_\ell)$, where $\boldsymbol{z}_\ell$ contains the centered measurements and $\boldsymbol{a}_\ell$ is the exact POD coefficient vector obtained from the corresponding complete snapshot. The linear estimator uses an affine map from the measurements to the POD coefficients, whereas the multilayer perceptron (MLP) uses a nonlinear map. Ridge regression \citep{hoerl1970} also uses an affine map and adds a quadratic penalty on its coefficient matrix $B$. For the ridge fit, the measurements and POD coefficients are standardized separately using training-set statistics. The matrix $B$ and the intercept $\boldsymbol{d}$ are determined by solving
\[
\min_{B,\boldsymbol{d}}
\left\{
\sum_{\ell=1}^{n_{\rm tr}}
\norm{\widetilde{\boldsymbol{a}}_\ell
      -B\widetilde{\boldsymbol{z}}_\ell
      -\boldsymbol{d}}^2
+\lambda\lVert B\rVert_{\rm F}^2
\right\},
\]
where the tildes denote standardized quantities, $\lambda$ is the regularization parameter, and $\lVert\cdot\rVert_{\rm F}$ denotes the Frobenius norm. The intercept $\boldsymbol{d}$ is unpenalized. The predicted coefficients are transformed back to the original POD coordinates before field reconstruction.

The POD modes are ordered by the fluctuation energy they capture. To assess spatial scale content, we apply the wavelet projections defined in Section~\ref{sec:scale} to the reference fields, their exact POD projections, and the sparse reconstructions on a common grid.

\subsection{Flow cases and tasks}

We consider two unsteady, two-dimensional flows. For the cylinder wake (NC) \citep{gunther2017}, we reconstruct the streamwise and transverse velocity components $(u,v)$. For the radial dam break (RDB) from PDEBench \citep{takamoto2022}, we reconstruct the water depth $h$.

The cylinder-wake dataset consists of 1501 snapshots from a Gerris simulation of flow past a no-slip cylinder of radius $0.0625$. The Reynolds number is $Re=160$, based on the cylinder diameter and the free-stream velocity. The snapshots span $t\in[0,15]$ at intervals of $\Delta t=0.01$. The original grid has 80 rows and 640 columns on $[-0.5,7.5]\times[-0.5,0.5]$. We retain the first 160 columns at the original resolution, giving an $80\times160$ grid on the near-wake region $[-0.5,1.5]\times[-0.5,0.5]$.

\begin{figure}[htbp!]
\centering
\includegraphics[width=\linewidth]{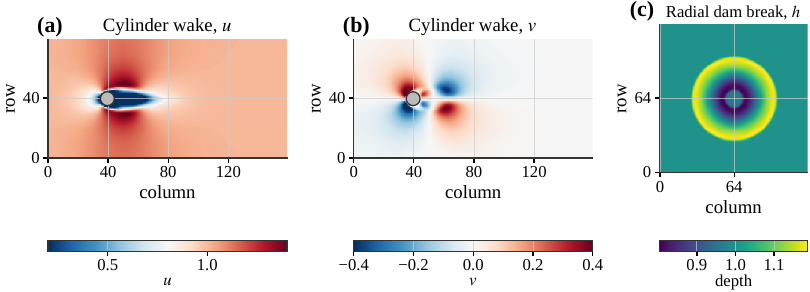}
\caption{Representative snapshots from the two flow cases. (a) Streamwise velocity $u$ and (b) transverse velocity $v$ of the cylinder wake at the same time instant. (c) Water depth $h$ in the radial dam break.}
\label{fig:F-02}
\end{figure}

The radial dam-break dataset is generated by solving the two-dimensional shallow-water equations on a $128\times128$ grid over $[-2.5,2.5] \times [-2.5,2.5]$. The initial water depth is 2 inside a circular region centred in the domain and 1 in the surrounding layer. The dataset contains 50 trajectories with 101 snapshots each. Figure~\ref{fig:F-02} shows representative reference fields for both cases.

For the cylinder wake, we evaluate the cross-sectional velocity deficit, an integral related to the momentum-deficit flux, upper-region circulation, and a near-wake enstrophy surrogate. For the radial dam break, we evaluate the water volume and the radial first moment of water depth within an interior window. Table~\ref{tab:tasks} gives the discrete definitions and normalization scales.

Wake velocities are normalized by the free-stream velocity, so that $U_\infty=1$. We compute discrete vorticity as $\omega=D_xv-D_yu$, where $D_x$ and $D_y$ use centred differences in the interior and first-order one-sided differences at the grid boundaries, with unit spacing in grid-index coordinates. In Table~\ref{tab:tasks}, the wake arguments $(x,y)$ denote the column and row indices, respectively. For the velocity-deficit task, we use the linear functional $J_{\rm def}$ in Table~\ref{tab:tasks}, obtained by dropping the constant free-stream contribution from the cross-sectional deficit. For each functional $J$, the normalization scale $s_J$ is the population standard deviation of the reference values $J(\boldsymbol{q})$ over the combined training and validation set for seed 0 (1201 NC snapshots and 4040 RDB snapshots). The resulting scale is used for all training seeds and evaluation settings for that functional.

\begin{table}[H]
\caption{Discrete physical quantities and their normalization scales $s_J$. All indices are zero-based. The near-wake region $\Omega_w$ spans rows 14--65 and columns 18--156. The water-depth window is $\Omega_h=\{12,\ldots,115\}\times\{13,\ldots,114\}$, where $r_{ij}=[(i-63.5)^2+(j-63.5)^2]^{1/2}$. The circulation sum includes all cells in its specified rectangle, including those occupied by the cylinder.}
\label{tab:tasks}
\centering\small
\begin{tabular}{lllr}
\toprule
Data & Task & Discrete definition & $s_J$\\
\midrule
NC & Velocity deficit & $J_{\rm def}=-\sum_{y=14}^{65}u(100,y)$ & 0.97127\\
NC & Upper circulation & $J_{\rm circ}=\sum_{y=14}^{39}\sum_{x=18}^{156}\omega(x,y)$ & 20.268\\
NC & Flux-related integral & $J_{\rm flux}=\sum_{y=14}^{65}u(100,y)[1-u(100,y)]$ & 1.2079\\
NC & Enstrophy surrogate & $J_{\rm ens}=\sum_{(x,y)\in\Omega_w}\omega(x,y)^2$ & 5.9269\\
RDB & Interior water volume & $J_{\rm vol}=\sum_{(i,j)\in\Omega_h}h_{ij}$ & 248.57\\
RDB & Radial first moment & $J_{\rm mom}=\sum_{(i,j)\in\Omega_h}r_{ij}h_{ij}$ & 9834.7\\
\bottomrule
\end{tabular}
\end{table}

\subsection{Multiscale evaluation}
\label{sec:scale}

We apply the same four-level orthogonal Daubechies-2 (db2) wavelet transform to the reference field $\boldsymbol{q}$, its exact POD projection $\boldsymbol{q}_r$, and the sparse reconstruction $\widehat{\boldsymbol{q}}$. The transform uses periodized boundary treatment and acts separately on each scalar component. The five bands, ordered from coarse to fine, are
\[
(b_1,\ldots,b_5)=(A_4,W_4,W_3,W_2,W_1),
\qquad
\mathcal B=\{b_1,\ldots,b_5\},
\]
where $A_4$ is the coarsest approximation band and $W_j$ groups the three directional detail subbands at level $j$. Let $\mathcal W$ denote the orthogonal wavelet transform and $D_b$ the diagonal mask that selects the coefficients in band $b$. The single-band and cumulative projectors are
\[
P_b=\mathcal W^\top D_b\mathcal W,\qquad
P_{\leq k}=\sum_{j=1}^k P_{b_j},\qquad k=1,\ldots,5.
\]
The projectors $P_b$ are mutually orthogonal and satisfy $P_{\leq 5}=I$. All projected fields are represented on the evaluation grid. For vector fields, the projectors act componentwise.

Let $f$ denote the scalar reference field used in the bandwise evaluation and $\widehat f$ its reconstructed counterpart. We use the streamwise velocity $u$ for the main cylinder-wake results and water depth $h$ for the radial dam break. Using discrete Euclidean norms, we define the relative errors
\begin{equation}
\GER_{\rm full}=\frac{\norm{\widehat{\boldsymbol{q}}-\boldsymbol{q}}}{\norm{\boldsymbol{q}}},\qquad
\GER_f=\frac{\norm{\widehat f-f}}{\norm{f}},\qquad
E_b=\frac{\norm{P_b(\widehat f-f)}}{\norm{P_bf}}.
\label{eq:errors}
\end{equation}
For the wake, $\GER_{\rm full}$ includes both velocity components. For the dam break, $\GER_{\rm full}=\GER_h$. To evaluate the exact POD projection, we replace $\widehat{\boldsymbol{q}}$ with $\boldsymbol{q}_r$ and $\widehat f$ with the corresponding scalar component of $\boldsymbol{q}_r$. Orthogonality gives $\norm{\widehat f-f}^2=\sum_{b\in\mathcal B}\norm{P_b(\widehat f-f)}^2$. When all reference band norms are nonzero, this identity yields
\begin{equation}
\GER_f^2=\sum_{b\in\mathcal B}\omega_b(f)E_b^2,\qquad
\omega_b(f)=\frac{\norm{P_bf}^2}{\norm{f}^2},\qquad
\sum_{b\in\mathcal B}\omega_b(f)=1.
\label{eq:orth}
\end{equation}
The weight $\omega_b(f)$ is the fraction of reference energy in band $b$, so a large relative error in a low-energy band can contribute little to $\GER_f$. For a zero-energy reference band, $E_b$ is undefined. The unnormalized orthogonal error decomposition still holds.

We measure scale recovery by counting consecutive bands that meet the field-error tolerance $\tau=0.05$, starting from the coarsest band:
\begin{equation}
\Sfull=\max\{k\in\{0,\ldots,5\}:E_{b_j}\leq\tau
\ \text{for all }j=1,\ldots,k\}.
\label{eq:sfull}
\end{equation}
If the coarsest band fails to meet the tolerance, then $\Sfull=0$.

For each physical quantity, we apply its functional $J$ to the projected field and compare the result with $J(\boldsymbol{q})$ from the complete reference field. Using the normalization scale $s_J$ from Table~\ref{tab:tasks}, we define
\begin{equation}
E_J^{\rm ref}(k)=\frac{|J(P_{\leq k}\boldsymbol{q})-J(\boldsymbol{q})|}{s_J},\qquad
E_J^{\rm rec}(k)=\frac{|J(P_{\leq k}\widehat{\boldsymbol{q}})-J(\boldsymbol{q})|}{s_J}.
\label{eq:task}
\end{equation}
The reference-field error determines how many bands are needed to evaluate the quantity within a prescribed tolerance. The reconstruction is computed once per snapshot, so $E_J^{\rm rec}(k)$ measures the effect of retaining additional bands of the same reconstruction. We write $E_J^{\rm rec}=E_J^{\rm rec}(5)$ for the error of the full reconstruction.

For each reference snapshot and functional $J$, we define the first and stable levels meeting the task tolerance $\epsilon_J=0.05$ as
\[
\begin{aligned}
k_{\rm first}
&=\min\{k\in\{1,\ldots,5\}:E_J^{\rm ref}(k)\leq\epsilon_J\},\\
k_{\rm stable}
&=\min\{k\in\{1,\ldots,5\}:E_J^{\rm ref}(\ell)\leq\epsilon_J
\ \text{for all }\ell=k,\ldots,5\}.
\end{aligned}
\]
Both levels exist because $E_J^{\rm ref}(5)=0$. They differ when the error exceeds the tolerance again after first meeting it.

The task risk is the mean squared normalized task error, with $\mathbb E$ denoting the average over the evaluation ensemble:
\begin{equation}
R_J^{\rm ref}(k)=\mathbb E\!\left[(E_J^{\rm ref}(k))^2\right],\qquad
R_J^{\rm rec}(k)=\mathbb E\!\left[(E_J^{\rm rec}(k))^2\right],\qquad
R_J=R_J^{\rm rec}(5).
\label{eq:risk}
\end{equation}
In paired comparisons, the two risk curves are evaluated on the same snapshots at every level.

In the POD rank study, the mean and basis are constructed from all available snapshots of each flow to characterize the spatial scales represented by the resulting POD space. The random-split experiments likewise use means and POD bases constructed from all snapshots of the respective datasets, with separate training, validation, and evaluation subsets. In the temporal holdout experiments, the mean and POD basis are constructed from the training blocks only. Within each split, exact POD projections and sparse reconstructions are evaluated on the same test snapshots. The learned estimators are trained on noise-free measurements, and observation noise is introduced only at evaluation. Supplementary Section~\ref{sup:sec:protocols} summarizes the datasets, splits, sensor layouts, and estimator settings.

The field-error tolerance $\tau=0.05$ determines the number of consecutively recovered bands, and the normalized task-error tolerance $\epsilon_J=0.05$ determines the scale requirements of the reference fields. In the conditional failure analysis, a reconstruction is classified as a task failure when its normalized full-reconstruction task error satisfies $E_J^{\rm rec}>0.02$.

\section{Reference-field scale and POD representation}
\label{sec:referencefield}
\subsection{Wavelet bands and energy}

\begin{figure}[tbp]
\centering
\includegraphics[width=\linewidth]{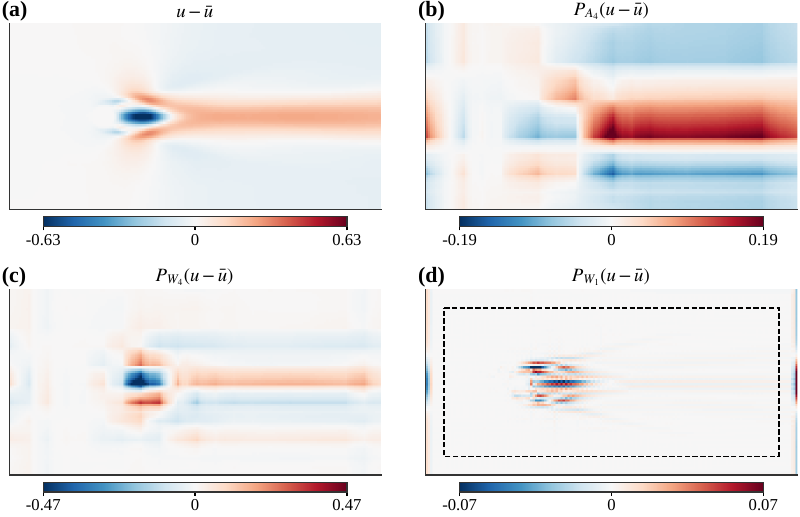}
\caption{Streamwise velocity fluctuation in cylinder-wake snapshot 71. (a) $u-\bar u$. (b--d) Its $A_4$, $W_4$, and $W_1$ components, respectively. Each panel has its own symmetric colour scale. The dashed rectangle in (d) outlines the interior region away from the periodized boundaries.}
\label{fig:F-03}
\end{figure}

Equation~\eqref{eq:orth} weights each band error by the corresponding share of reference-field energy. Figure~\ref{fig:F-03} illustrates the spatial structures in selected bands of the streamwise velocity fluctuation $u-\bar u$ for one cylinder-wake snapshot. The coarse approximation $A_4$ captures the broad pattern extending downstream, $W_4$ resolves alternating variations near the wake edges, and $W_1$ reveals finer variations near the wake.

\begin{figure}[tbp]
\centering
\includegraphics[width=\linewidth]{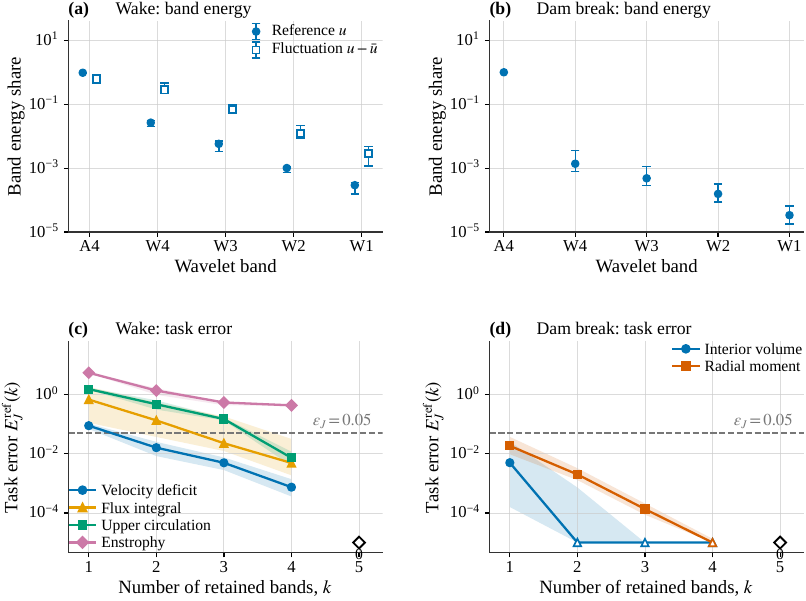}
\caption{Reference-field band energy shares and task truncation errors. (a,b) Filled circles show median band energy shares across snapshots, with whiskers spanning the 5th to 95th percentiles. Open squares show the band energy shares of the wake fluctuation $u-\bar u$. (c,d) Curves show the median normalized task error $E_J^{\rm ref}(k)$, and shading shows the interquartile range. The dashed line marks the task tolerance $\epsilon_J=0.05$. Open triangles mark errors displayed at the lower plotting limit for $k<5$. At $k=5$, all task errors are zero and are represented by a single open diamond at the lower plotting limit in each panel.}
\label{fig:F-04}
\end{figure}

Figure~\ref{fig:F-04}(a,b) shows that the coarsest band $A_4$ contains most of the energy in both reference fields. The median energy share in $A_4$ is $96.63\%$ for the streamwise velocity $u$ in the cylinder wake and $99.79\%$ for the water depth $h$ in the radial dam break. In the wake, the share in $A_4$ is lower for the fluctuation field $u-\bar u$, and $W_4$ contains a substantial fraction of the fluctuation energy. To determine how much spatial detail each physical quantity requires, we examine how its error changes as successively finer bands are retained.

\subsection{Task scale requirements}

For each task and each snapshot, we compute the normalized error by comparing the task value obtained with the $k$ coarsest wavelet bands to that obtained from the complete reference field. The analysis uses 1501 cylinder-wake snapshots and 1010 radial dam-break snapshots (Supplementary Section~\ref{sup:sec:protocols}). For each $k$, Figure~\ref{fig:F-04}(c,d) shows the median and interquartile range of these errors across snapshots. Table~\ref{tab:requirements} reports the median numbers of bands needed to first meet the tolerance and to remain within it at all subsequent levels. Both dam-break integrals typically meet the tolerance with $A_4$ alone. For the wake tasks, the median requirements range from two bands for velocity deficit to all five bands for the enstrophy surrogate.

\begin{table}[H]
\caption{Reference-field task scale requirements at $\epsilon_J=0.05$. For each task, the table reports the medians of $E_J^{\rm ref}(1)$, $k_{\rm first}$, and $k_{\rm stable}$ across snapshots.}
\label{tab:requirements}
\centering\small
\begin{tabular}{llrrr}
\toprule
Data & Task & $E_J^{\rm ref}(1)$ & $k_{\rm first}$ & $k_{\rm stable}$ \\
\midrule
RDB & Interior water volume & 0.005 & 1 & 1 \\
RDB & Radial first moment & 0.018 & 1 & 1 \\
NC & Velocity deficit & 0.088 & 2 & 2 \\
NC & Flux-related integral & 0.673 & 3 & 3 \\
NC & Upper circulation & 1.517 & 4 & 4 \\
NC & Enstrophy surrogate & 5.412 & 5 & 5 \\
\bottomrule
\end{tabular}
\end{table}

The six tasks differ in how they use the field and which spatial variations affect their values. The interior water volume integrates water depth over an interior window, and the radial first moment weights the depth by distance from the centre. Both tasks typically meet the tolerance with $A_4$ alone. In the wake, the velocity deficit integrates the streamwise velocity along a prescribed cross-section and typically requires the first detail band $W_4$. The flux-related integral applies the quadratic function $u(1-u)$ before integration over the same cross-section, so its sensitivity to a velocity perturbation depends on the local velocity. For upper circulation, the discrete curl sum reduces exactly to a boundary sum of tangential velocities. At the first three truncation levels, the edge between rows 39 and 40 accounts for most of the summed absolute edge contributions to the truncation error (Supplementary Section~\ref{sup:sec:identities}). The enstrophy surrogate sums squared vorticity and is sensitive to fine-scale velocity gradients. Its median requirement extends to the finest band $W_1$.

The number of bands needed to meet the tolerance can vary across snapshots of the same flow. For the flux-related integral, the median first-passing count is three bands, and the 90th percentile is five. Snapshots with a larger combined energy share in $W_2$ and $W_1$ tend to require more bands to meet the flux-integral tolerance (Spearman's $\rho=0.515$). For upper circulation, the required number of bands also depends on the integration region. Excluding the solid-body cells from the vorticity sum reduces the median first-passing and stable counts from four bands to three. If the original circulation definition is retained and only the contribution from the solid-body columns along the edge between rows 39 and 40 is subtracted from the truncation error, both medians remain at four (Supplementary Table~\ref{sup:tab:boundary}).

\subsection{Scale representation by POD}

The scale requirements in Table~\ref{tab:requirements} motivate an examination of how accurately the POD space represents each wavelet band. We evaluate the relative band errors of the exact rank-$r$ POD projection $\boldsymbol{q}_r$ defined in Section~\ref{sec:sparseRec}, using the error measures in Section~\ref{sec:scale}. The projection coefficients are computed from the full reference field, so these errors quantify the accuracy of the POD representation before coefficient estimation from sparse measurements.

\begin{figure}[tbp]
\centering
\includegraphics[width=\linewidth]{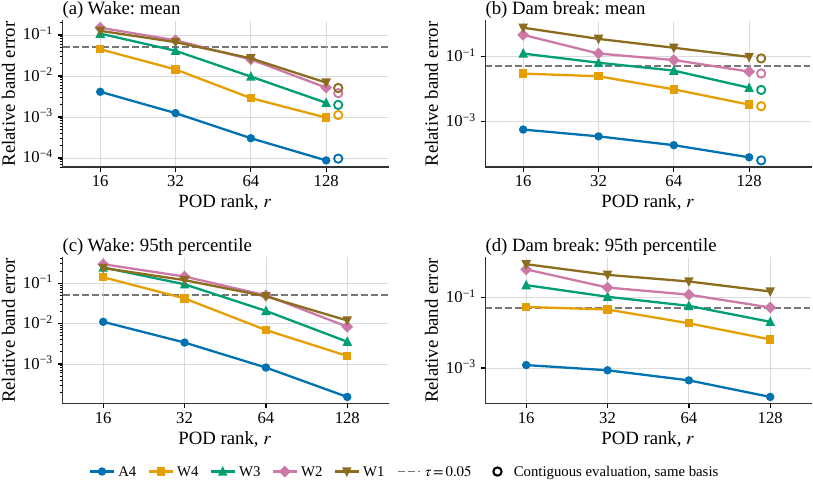}
\caption{Relative band errors of exact POD projections versus rank $r$ for the cylinder wake (left) and radial dam break (right). The upper and lower rows show the mean and 95th percentile across snapshots, respectively. The dashed line marks the field-error tolerance $\tau=0.05$. Open circles show mean errors on contiguous snapshot blocks using the same rank-128 POD bases.}
\label{fig:F-05}
\end{figure}

Using the all-frame POD bases described in Section~\ref{sec:scale}, we evaluate projection errors on the test sets of 300 cylinder-wake snapshots and 1010 radial dam-break snapshots. The open circles in Figure~\ref{fig:F-05}(a,b) show mean errors for the same rank-128 bases on additional contiguous blocks of 300 snapshots, covering frames 1201--1500 for the wake and 4040--4339 for the dam break. At $r=128$, the 95th-percentile projection error for the wake is below the field-error tolerance $\tau=0.05$ in all five bands. For the dam break, the rank-16 projection already represents the coarsest band $A_4$ with a small relative error. This band typically suffices for both dam-break integrals in the reference-field truncation analysis (Table~\ref{tab:requirements}).

To examine how the wake POD modes represent different spatial scales, let $\varsigma_j$ be the singular value of the centred snapshot matrix associated with POD mode $\boldsymbol{\phi}_j$. We define the contribution of mode $j$ to the fluctuation energy in band $b$ and the cumulative fraction captured by the first $\ell$ modes as
\begin{equation}
w_{j,b}=\varsigma_j^2\norm{P_b\boldsymbol{\phi}_j}^2,\qquad
C_b(\ell)=\frac{\sum_{j=1}^{\ell}w_{j,b}}{\sum_{j=1}^{128}w_{j,b}},
\qquad 1\leq \ell\leq 128.
\label{eq:modal}
\end{equation}
The projection $P_b$ acts separately on both velocity components. The denominator normalizes the cumulative energy by the contribution of the first 128 modes to the same band. Table~\ref{tab:modes} shows that the first two POD modes account for at least $50\%$ of the fluctuation energy in every band within the rank-128 representation. At the $99\%$ threshold, $A_4$ and $W_4$ require 12 and 17 modes, respectively, while $W_2$ and $W_1$ require 44 and 45. Thus, capturing nearly all of the fluctuation energy in the two finest bands requires retaining more higher-index POD modes.

\begin{table}[H]
\caption{Minimum number of leading wake POD modes $\ell$ required to reach $C_b(\ell)\geq p$ in each wavelet band, for target fractions $p\in\{50\%,90\%,99\%\}$. The fractions are relative to the energy in the same band within the rank-128 representation.}
\label{tab:modes}
\centering\small
\begin{tabular}{lrrr}
\toprule
Band & $50\%$ & $90\%$ & $99\%$ \\
\midrule
$A_4$ & 2 & 3 & 12 \\
$W_4$ & 2 & 5 & 17 \\
$W_3$ & 2 & 11 & 30 \\
$W_2$ & 2 & 13 & 44 \\
$W_1$ & 2 & 12 & 45 \\
\bottomrule
\end{tabular}
\end{table}

\enlargethispage{2\baselineskip}
These exact-projection results provide a baseline for the next section, which examines how accurately the same scales are recovered when the POD coefficients are estimated from sparse measurements.

\section{Scale recovery from sparse observations}
\label{sec:scalerecovery}
Section~\ref{sec:referencefield} identifies the spatial scales required by each physical quantity and examines how accurately the POD space represents those scales when the projection coefficients are computed from complete reference snapshots. We now focus on the cylinder wake and ask how much of this spatial detail can be recovered when the coefficients are estimated from sparse observations. We first vary the sensor count and noise level, and then compare exact POD projection with sparse reconstruction on snapshots from contiguous time windows excluded from training.

\subsection{Sensor count and observation noise}
\label{sec:obscond}

The exact rank-128 POD projection in Figure~\ref{fig:F-05} provides a reference for the scales that the reduced space can represent. Table~\ref{tab:budget} assesses scale recovery for the streamwise velocity $u$ using the mean of the per-snapshot consecutive recovered-band counts $\Sfull$ at $\tau=0.05$ and the mean relative errors in individual wavelet bands. For the transverse velocity $v$, Supplementary Table~\ref{sup:tab:components} reports errors in bands $W_4$ through $W_1$ and consecutive recovered-band counts for selected noise-free configurations.

The upper panel of Table~\ref{tab:budget} compares the mean consecutive recovered-band counts of the three estimators. With noise-free observations, increasing the sensor count from 10 to 50 raises the mean count from 1.26 to 3.89 for Ridge and from 1.01 to 2.22 for Gappy POD. The MLP already achieves 4.50 bands on average with 10 sensors and changes little as sensors are added. At $\sigma=0.01$, the MLP benefits more from additional sensors, with its mean count rising from 1.54 to 3.45. The Ridge counts are close to zero at all four sensor counts, and the Gappy POD count peaks at $M=30$ among the sensor counts shown.

The middle panel shows how observation noise affects each band for the MLP at $M=20$. As $\sigma$ increases from 0 to 0.01 and then to 0.1, the mean consecutive count falls from 4.55 to 1.59 and then to 0.15. Over this range, the mean relative error rises from 0.0398 to 0.8295 in $W_1$ and from 0.0011 to 0.0886 in $A_4$. The increase is larger in absolute terms for $W_1$ and larger relative to the noise-free error for $A_4$. The coarse-band error matters directly for the count, since any snapshot whose $A_4$ error exceeds $\tau$ is assigned $\Sfull=0$.

The lower panel shows how increasing the sensor count affects each band for Ridge with noise-free observations. From $M=10$ to $M=50$, the mean relative errors decrease in all five bands. In particular, the mean $W_1$ error falls from 0.1553 to 0.0460. The additional sensors therefore improve both the mean consecutive count and the representation of the finest band for Ridge in the noise-free case. Supplementary Figure~\ref{sup:fig:F-S02} presents the broader sensor--noise comparison.
\begin{table}[H]
\caption{Scale recovery of the streamwise velocity for selected sensor counts $M$ and observation noise levels $\sigma$. $\overline{\Sfull}$ is the mean of the per-snapshot consecutive recovered-band counts at $\tau=0.05$. Entries under the wavelet band labels are mean relative band errors. MLP results are averaged over three training seeds.}
\label{tab:budget}
\centering\footnotesize
\setlength{\tabcolsep}{4pt}
\begin{tabular}{l*{6}{>{\centering\arraybackslash}p{1.35cm}}}
\toprule
\multicolumn{7}{l}{\makebox[0pt][l]{\textbf{(a) Mean consecutive recovered-band counts for the three estimators}}} \\
Estimator & $\sigma$ & $M=10$ & $M=20$ & $M=30$ & $M=50$ & \\
\midrule
MLP       & 0    & 4.50 & 4.55 & 4.67 & 4.66 & \\
Ridge     & 0    & 1.26 & 1.63 & 2.63 & 3.89 & \\
Gappy POD & 0    & 1.01 & 1.29 & 1.38 & 2.22 & \\
MLP       & 0.01 & 1.54 & 1.59 & 3.17 & 3.45 & \\
Ridge     & 0.01 & 0.04 & 0.00 & 0.00 & 0.00 & \\
Gappy POD & 0.01 & 0.24 & 0.35 & 1.07 & 0.80 & \\
\midrule
\multicolumn{7}{l}{\makebox[0pt][l]{\textbf{(b) Effect of observation noise on the MLP at $M=20$}}} \\
$\sigma$ & $A_4$ & $W_4$ & $W_3$ & $W_2$ & $W_1$ & $\overline{\Sfull}$ \\
\midrule
0    & 0.0011 & 0.0093 & 0.0224 & 0.0381 & 0.0398 & 4.55 \\
0.01 & 0.0098 & 0.0602 & 0.0938 & 0.1166 & 0.1100 & 1.59 \\
0.1  & 0.0886 & 0.5241 & 0.7577 & 0.8988 & 0.8295 & 0.15 \\
\midrule
\multicolumn{7}{l}{\makebox[0pt][l]{\textbf{(c) Effect of sensor count on Ridge at $\sigma=0$}}} \\
$M$ & $A_4$ & $W_4$ & $W_3$ & $W_2$ & $W_1$ & \\
\midrule
10 & 0.0090 & 0.0828 & 0.1613 & 0.2020 & 0.1553 & \\
50 & 0.0008 & 0.0116 & 0.0326 & 0.0563 & 0.0460 & \\
\bottomrule
\end{tabular}
\end{table}

\subsection{Temporal holdout}

For each temporal holdout, we reserve 300 consecutive test snapshots and a separate validation block of 120 snapshots. A 63-frame guard interval, approximately one vortex-shedding period, separates each end of the test window from the surrounding data. Within each holdout, the exact POD projection and the MLP reconstruction share the rank-128 basis constructed from the training blocks, as described in Section~\ref{sec:scale}. The MLP uses the same 20-sensor layout and noise-free observations in all three holdouts.

We evaluate the exact POD projection and the MLP reconstruction on the same held-out snapshots using the mean consecutive recovered-band count $S_{\rm full}$ for streamwise velocity at $\tau=0.05$. Table~\ref{tab:mlpholdout} also reports the random-split results, which use the all-frame POD basis.

\begin{table}[H]
\caption{Scale recovery of the streamwise velocity $u$ for the random split and three contiguous test windows at $M=20$ and $\sigma=0$. Entries are mean consecutive recovered-band counts $\overline{\Sfull}$ at $\tau=0.05$. The exact projection and MLP reconstruction use the same rank-128 POD basis within each split. MLP results are averaged over three training seeds.}
\label{tab:mlpholdout}
\centering\small
\begin{tabular}{lcrr}
\toprule
Split & Test frames & Exact POD projection & MLP reconstruction \\
\midrule
Random   & 300 randomly selected frames & 5.00 & 4.55 \\
Window A & 683--982                     & 5.00 & 2.00 \\
Window B & 1083--1382                   & 5.00 & 4.59 \\
Window C & 383--682                     & 2.14 & 1.03 \\
\bottomrule
\end{tabular}
\end{table}

The paired results within each test window distinguish the accuracy of the POD representation from the accuracy of coefficient estimation. In window A, the exact projection achieves a mean count of 5.00, and the MLP reconstruction achieves 2.00. The training-block basis represents all five bands within the tolerance, and the reduction in the count occurs when the coefficients are estimated from sparse observations. In window B, both counts are close to their random-split values, showing that accurate scale recovery is possible on a temporally separated test window. In window C, the exact POD projection meets the tolerance in fewer consecutive bands, and estimating the coefficients from sparse observations reduces this count further. The comparison across windows shows that the relative importance of POD representation and coefficient estimation varies with the test window. The next section examines how the errors in computed physical quantities change as successively finer wavelet bands of the same reconstructed field are retained.

\section{Task fidelity of reconstructed fields}

Sections~\ref{sec:referencefield} and~\ref{sec:scalerecovery} established which scales are required to evaluate the physical quantities and how accurately those scales can be recovered from sparse observations. We first compare reconstructions with similar global field errors and examine how signed reconstruction errors contribute to the computed quantities. We then answer the second research question by measuring how task risk changes as successive bands of the same reconstruction are retained. Finally, we assess whether band errors help identify task failures among reconstructions that satisfy a global field-error cutoff.

\subsection{Field and task errors}
\label{sec:fieldtask}

\begin{figure}[H]
\centering
\includegraphics[width=\linewidth]{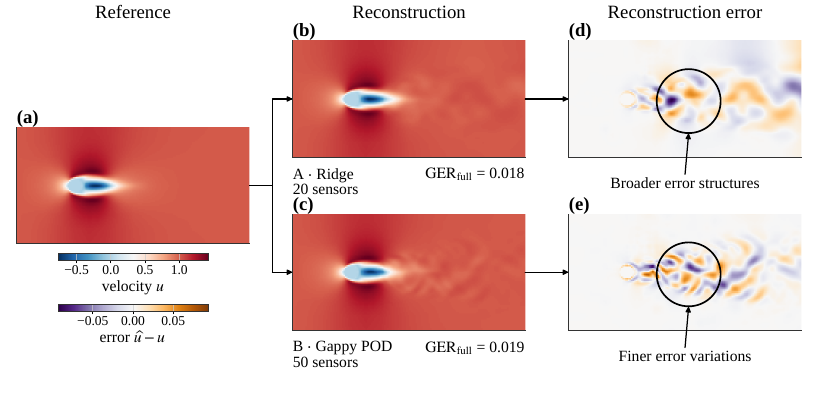}
\caption{Reference field and two noise-free reconstructions of cylinder-wake frame 71. (a) Reference streamwise velocity $u$. (b,c) Reconstructions A (Ridge, 20 sensors) and B (Gappy POD, 50 sensors). (d,e) Their streamwise velocity errors on a shared zero-centred colour scale. The circles mark the same region in both error fields. Supplementary Section~\ref{sup:sec:grid} describes the case selection.}
\label{fig:F-06}
\end{figure}

Figure~\ref{fig:F-06} compares two noise-free reconstructions of the same cylinder-wake snapshot. Reconstruction A uses Ridge with 20 sensors, and reconstruction B uses Gappy POD with 50 sensors. Their full-state global relative errors agree to within $6\%$, yet the magnitude of the velocity-deficit error for B is about one-sixteenth of that for A. The two error fields also differ in spatial structure. In the marked region, the errors in reconstruction A form broader patches, while those in reconstruction B vary over shorter spatial distances.

\begin{figure}[H]
\centering
\includegraphics[width=\linewidth]{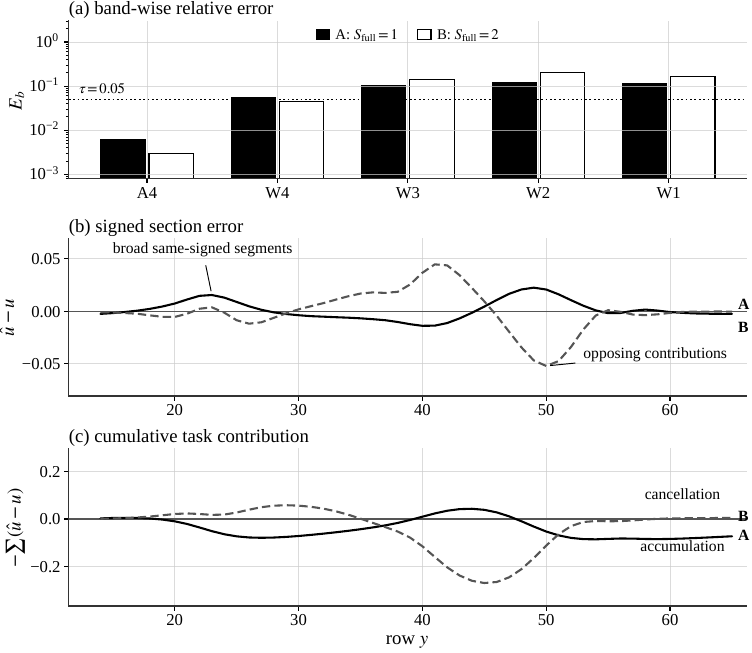}
\caption{Band errors and velocity-deficit errors for the reconstructions in Figure~\ref{fig:F-06}. (a) Relative band errors $E_b$ and the field-error tolerance $\tau=0.05$. The consecutive recovered-band counts are $\Sfull=1$ for A and $\Sfull=2$ for B. (b) Signed streamwise velocity error $\widehat u-u$ along the integration section. (c) Cumulative sum of $-(\widehat u-u)$ along the integration section.
The endpoint of each curve gives the signed velocity-deficit error.}
\label{fig:F-07}
\end{figure}

Figure~\ref{fig:F-07}(a) shows that A meets the band-error tolerance in $A_4$ alone, while B meets it in both $A_4$ and $W_4$. B nevertheless has larger relative errors in several finer bands. To explain its smaller velocity-deficit error, we examine the signed streamwise velocity error along the integration section in Figure~\ref{fig:F-07}(b,c). For A, deviations of the same sign persist over broad portions of the section, and the magnitude of their signed sum is about one fifth of the sum of their magnitudes. For B, positive and negative deviations largely cancel, leaving less than $1\%$ of the summed magnitudes in the signed total. This cancellation accounts for the smaller velocity-deficit error of B.

We assess how often similar field errors lead to different task outcomes by matching reconstructions of the same snapshot whose full-state global relative errors differ by at most $1\%$ in relative terms. Each reconstruction is used at most once, yielding 2205 pairs across 648 snapshots. For each of the four wake tasks, between $17\%$ and $23\%$ of the matched pairs lie on opposite sides of the normalized task-error tolerance of $0.02$. For velocity deficit, this proportion is $22.8\%$ (Supplementary Table~\ref{sup:tab:paired}). The pair in Figures~\ref{fig:F-06} and~\ref{fig:F-07} was selected separately for illustration by maximizing the task-error difference among candidate pairs satisfying a $20\%$ relative matching tolerance on global field error.
\subsection{Task-error propagation}

Figure~\ref{fig:F-07}(b,c) shows how signed errors at different locations along the integration section combine to give the velocity-deficit error. We now decompose the error by wavelet band to examine how different spatial scales contribute to the error in each physical quantity.

For a linear task, write $J(\boldsymbol{q})=\langle\boldsymbol{g}_J,\boldsymbol{q}\rangle$, where $\boldsymbol{g}_J$ contains the weights of the discrete task functional. For velocity deficit, the weights are $-1$ on the streamwise velocity along the integration section and zero elsewhere. For upper circulation, the weights follow from the discrete curl and the integration mask. Let $\boldsymbol{e}=\widehat{\boldsymbol{q}}-\boldsymbol{q}$ be the reconstruction error. Its wavelet decomposition gives
\begin{equation}
\Delta J=J(\widehat{\boldsymbol{q}})-J(\boldsymbol{q})
=\sum_{b\in\mathcal B}c_b,
\qquad
c_b=\langle\boldsymbol{g}_J,P_b\boldsymbol{e}\rangle.
\label{eq:attribution}
\end{equation}
Here $c_b$ is the signed contribution of the error in band $b$. Because $P_b$ is an orthogonal projector, only the component $P_b\boldsymbol{g}_J$ of the task weights contributes to $c_b$. The Cauchy--Schwarz inequality then gives
\begin{equation}
c_b=\langle P_b\boldsymbol{g}_J,P_b\boldsymbol{e}\rangle,
\qquad
|c_b|\leq\norm{P_b\boldsymbol{g}_J}\,\norm{P_b\boldsymbol{e}}.
\label{eq:taskweight}
\end{equation}
The contribution depends on the magnitudes of the band error and the projected task weights, as well as their alignment. A large band error can therefore yield a small $|c_b|$ when the two vectors are nearly orthogonal. To quantify cancellation across bands, we define
\begin{equation}
\kappa=\frac{|\Delta J|}{\sum_{b\in\mathcal B}|c_b|},
\qquad \sum_{b\in\mathcal B}|c_b|>0.
\label{eq:cancellation}
\end{equation}
The triangle inequality gives $0\leq\kappa\leq1$. Values near zero indicate strong cancellation across bands, while values near one indicate little cancellation.

\begin{figure}[htbp!]
\centering
\includegraphics[width=\linewidth]{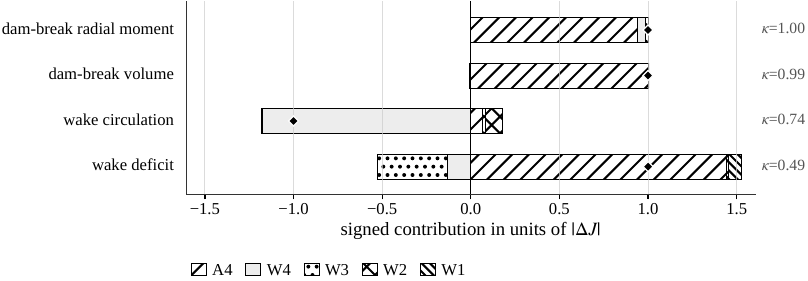}
\caption{Signed band contributions to the four linear task errors, shown for one snapshot per task. The bars show $c_b/|\Delta J|$, stacked separately by sign. The diamond marks the signed total $\Delta J/|\Delta J|$, equal to $+1$ or $-1$. Individual normalized contributions can exceed one in magnitude when contributions from different bands cancel. The displayed $\kappa$ quantifies this cancellation.}
\label{fig:F-08}
\end{figure}

Figure~\ref{fig:F-08} illustrates how signed contributions from different wavelet bands combine to give the net error, using one snapshot per linear task. Table~\ref{tab:linearsummary} summarizes the band contributions and cross-band cancellation across snapshots for the MLP reconstructions at $M=20$ and $\sigma=0$. The median $\kappa$ is lower for the two wake tasks ($0.585$--$0.692$) than for the two dam-break integrals ($0.952$--$0.974$), indicating stronger cross-band cancellation in the evaluated wake reconstructions. In the two dam-break integrals, $A_4$ accounts for $95\%$ and $96\%$ of the summed magnitudes of the mean signed contributions, respectively. For velocity deficit, $W_4$ has the largest share by this measure ($51\%$).

\begin{table}[htbp!]
\caption{Band shares and cross-band cancellation for the MLP at $M=20$ and $\sigma=0$, based on 100 cylinder-wake and 202 radial dam-break snapshots. The share of band $b$ is $100|\mathbb E[c_b]|/\sum_{b'\in\mathcal B}|\mathbb E[c_{b'}]|$, with the signed mean computed across snapshots before taking its magnitude. The median and interquartile range (IQR) are computed from the per-snapshot values of $\kappa$.}
\label{tab:linearsummary}
\centering\small
\begin{tabular}{llrrrl}
\toprule
Data & Task & $A_4$ share (\%) & $W_4$ share (\%) & Median $\kappa$ & IQR \\
\midrule
NC  & Velocity deficit      & 34 & 51 & 0.692 & $[0.388,0.900]$ \\
NC  & Upper circulation     & 48 & 31 & 0.585 & $[0.353,0.816]$ \\
RDB & Interior water volume & 95 &  2 & 0.974 & $[0.925,0.993]$ \\
RDB & Radial first moment   & 96 &  1 & 0.952 & $[0.853,0.983]$ \\
\bottomrule
\end{tabular}
\end{table}

For the two nonlinear wake tasks, an expansion about the reference field gives the exact signed task errors. Let $e_u=\widehat u-u$ on the cross-section $x=100$ and $\delta\omega=\widehat\omega-\omega$ in the wake region $\Omega_w$. Then
\begin{equation}
\begin{aligned}
\Delta J_{\rm flux}
&=\sum_{\text{station}}\left[(1-2u)e_u-e_u^2\right],\\
\Delta J_{\rm ens}
&=2\langle\omega,\delta\omega\rangle_{\Omega_w}
+\left\lVert\delta\omega\right\rVert_{\Omega_w}^{2}.
\end{aligned}
\label{eq:nonlinear}
\end{equation}
The first-order term depends on the alignment of the error with the reference-dependent weights. The second-order term is nonpositive for the flux-related integral and nonnegative for the enstrophy surrogate. We evaluate both terms over the full task region for each snapshot and then compute their root-mean-square (RMS) values across the test snapshots for each configuration. Table~\ref{tab:nonlinear_errors} shows that the first-order term dominates the flux-related error in all four configurations. For the enstrophy surrogate, the total task-error RMS is smaller than the first-order RMS in both MLP configurations and in the Ridge configuration, indicating partial cancellation between the two terms across snapshots. In the Gappy POD configuration with $M=50$, the second-order RMS is nearly three times the first-order RMS. Thus, the enstrophy error depends both on the magnitude of the vorticity error and on its alignment with the reference vorticity.

\begin{table}[htbp!]
\caption{First- and second-order contributions to the nonlinear wake task errors, over the 300 test snapshots of each arm at $\sigma=0$. The second and third columns report RMS values divided by the task scale $s_J$. The last column gives the ratio of the first-order RMS to the total task-error RMS.}
\label{tab:nonlinear_errors}
\centering\small
\begin{tabular}{lrrr}
\toprule
Configuration & First-order RMS/$s_J$ & Second-order RMS/$s_J$ & RMS ratio \\
\midrule
\multicolumn{4}{l}{\textit{Flux-related integral}} \\
MLP, $M=20$       & 0.025 & 0.001 & 0.99 \\
MLP, $M=50$       & 0.025 & 0.001 & 0.99 \\
Ridge, $M=20$     & 0.149 & 0.022 & 1.05 \\
Gappy POD, $M=50$ & 0.068 & 0.018 & 0.97 \\
\midrule
\multicolumn{4}{l}{\textit{Enstrophy surrogate}} \\
MLP, $M=20$       & 0.077 & 0.022 & 1.27 \\
MLP, $M=50$       & 0.077 & 0.024 & 1.36 \\
Ridge, $M=20$     & 0.496 & 0.291 & 1.67 \\
Gappy POD, $M=50$ & 0.125 & 0.370 & 0.33 \\
\bottomrule
\end{tabular}
\end{table}

\subsection{Bandwise changes in task risk}
\label{sec:gains}
Section~\ref{sec:referencefield} identified the scales needed to evaluate physical quantities on the reference fields, and Section~\ref{sec:scalerecovery} examined how accurately scales are recovered from sparse observations. We now examine how task accuracy changes as successively finer bands of the same reconstruction are retained. For each test snapshot, we apply $P_{\leq k}$ to both fields and use the task value $J(\boldsymbol{q})$ on the complete reference field as the common target. Using the risks defined in Section~\ref{sec:scale}, we measure the effect of adding band $b_{k+1}$ by
\begin{equation}
\Delta R_J^{\rm ref}(k)=R_J^{\rm ref}(k)-R_J^{\rm ref}(k+1),
\qquad
\Delta R_J^{\rm rec}(k)=R_J^{\rm rec}(k)-R_J^{\rm rec}(k+1),
\qquad k=1,\ldots,4.
\label{eq:marginal}
\end{equation}
Positive and negative values indicate a decrease and an increase in task risk, respectively.

\begin{figure}[tbp]
\centering
\includegraphics[width=\linewidth]{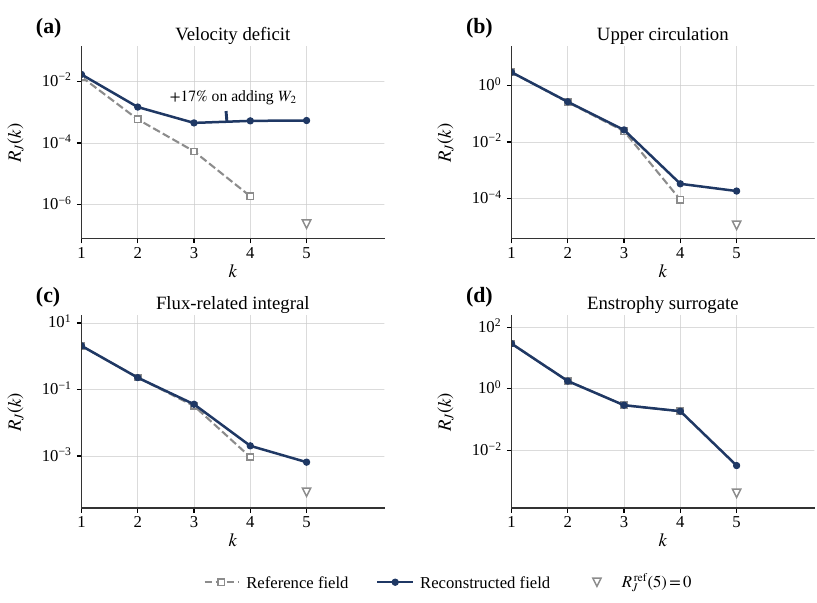}
\caption{Task risks as successively finer wavelet bands are retained. Both curves in each panel use the same 300 cylinder-wake test snapshots. The reconstructions are from the seed-0 MLP at $M=50$ and $\sigma=0$. Dashed curves with open markers show $R_J^{\rm ref}(k)$, and solid curves with filled markers show $R_J^{\rm rec}(k)$. Open triangles indicate zero reference-field risk at $k=5$. The annotation in (a) marks the increase in reconstructed velocity-deficit risk upon adding $W_2$.}
\label{fig:F-10}
\end{figure}

Figure~\ref{fig:F-10} compares the two risks for the four cylinder-wake tasks using noise-free MLP reconstructions with 50 sensors. For upper circulation, the flux-related integral, and the enstrophy surrogate, each additional band lowers both risks. For velocity deficit, adding $W_4$ gives the largest reduction in reconstructed risk, and adding $W_3$ lowers it further. Adding $W_2$ lowers the reference-field risk but raises the reconstructed risk by approximately $17\%$ relative to its value at $k=3$. The block-bootstrap interval for $\Delta R_J^{\rm rec}(3)$ is $[-1.3\times10^{-4},-2.6\times10^{-5}]$ (Supplementary Section~\ref{sup:sec:marginal}). Adding the finest band $W_1$ produces a further, smaller increase in reconstructed risk.

For a test snapshot, let $r_k=J(P_{\leq k}\widehat{\boldsymbol{q}})-J(\boldsymbol{q})$ be the signed task residual after retaining the first $k$ bands. The normalized task error is $E_J^{\rm rec}(k)=|r_k|/s_J$, and its mean square over the test snapshots is $R_J^{\rm rec}(k)=\mathbb E[r_k^2]/s_J^2$. With all five bands retained, $r_5$ equals the signed error $\Delta J$ analyzed in the preceding subsection. Let $d_{k+1}=J(P_{\leq k+1}\widehat{\boldsymbol{q}})-J(P_{\leq k}\widehat{\boldsymbol{q}})$ be the change in task value upon adding band $b=b_{k+1}$. Since the two residuals share the same reference value, $r_{k+1}=r_k+d_{k+1}$, and hence
\begin{equation}
\begin{aligned}
s_J^2\Delta R_J^{\rm rec}(k)
&=\mathbb E[r_k^2]-\mathbb E[(r_k+d_{k+1})^2]\\
&=-2\mathbb E[r_kd_{k+1}]-\mathbb E[d_{k+1}^{2}].
\end{aligned}
\label{eq:gaininteraction}
\end{equation}
Write $\Delta R_J^{\rm rec}(k)=C-Q$, where $C=-2\mathbb E[r_kd_{k+1}]/s_J^2$ is the contribution of the cross term to the risk reduction and $Q=\mathbb E[d_{k+1}^{2}]/s_J^2$ is the normalized mean square of the increment. The risk decreases when $C>Q$ and increases when $C<Q$. Thus, even when the increment tends to offset the existing residual ($C>0$), the risk rises if that contribution is smaller than $Q$.

For a linear task, the increment depends only on the added band. Using Eq.~\eqref{eq:attribution}, we write
\[
d_{k+1}=\langle\boldsymbol{g}_J,P_b\widehat{\boldsymbol{q}}\rangle
=\langle\boldsymbol{g}_J,P_b\boldsymbol{q}\rangle+c_b,
\]
where the two terms on the right are the contributions of the reference band and its reconstruction error, respectively. For velocity deficit in Figure~\ref{fig:F-10}, the interaction of the reference $W_2$ contribution with $r_3$ accounts for most of the negative value of $C$. Keeping the first three reconstructed bands and adding the reference $W_2$ still raises the risk, by approximately $90\%$ of the increase obtained with the reconstructed $W_2$. For upper circulation, the same replacement leaves the risk reduction unchanged to the reported precision (Supplementary Table~\ref{sup:tab:split}). Across the tested MLP configurations, $Q$ for the velocity-deficit increment is similar, while $C$ changes sign. Adding $W_2$ lowers the risk without noise at $M=10$ and $M=30$ and raises it at both tested noise levels at $M=50$ (Supplementary Table~\ref{sup:tab:mconfig}).

For the two quadratic tasks, we apply Eq.~\eqref{eq:nonlinear} about the field formed by the first $k$ reconstructed bands. Let $u_k$ and $\omega_k$ denote its streamwise velocity and vorticity, and let $\delta u_b$ and $\delta\omega_b$ denote the corresponding contributions from the added band $P_b\widehat{\boldsymbol{q}}$. Then
\begin{align*}
d_{k+1}^{\rm flux}
&=\sum_{\text{station}}\left[(1-2u_k)\delta u_b-(\delta u_b)^2\right],\\
d_{k+1}^{\rm ens}
&=2\langle\omega_k,\delta\omega_b\rangle_{\Omega_w}
+\left\lVert\delta\omega_b\right\rVert_{\Omega_w}^{2}.
\end{align*}
The terms linear in the added band are weighted by $1-2u_k$ and $2\omega_k$, respectively, so the same band can produce different task increments depending on the coarser field to which it is added. For both linear and quadratic tasks, adding a band lowers the risk when the reduction due to its interaction with the existing residual exceeds the normalized mean square of the task increment.

\subsection{Diagnosing task failures}

The preceding analysis showed that reconstructions with similar global field errors can yield different task errors. We now assess whether relative wavelet-band errors help identify task failures among reconstructions that satisfy a global field-error cutoff. The analysis uses evaluation records with available reference fields. A task failure occurs when $E_J^{\rm rec}>0.02$.

\begin{figure}[H]
\centering
\includegraphics[width=\linewidth]{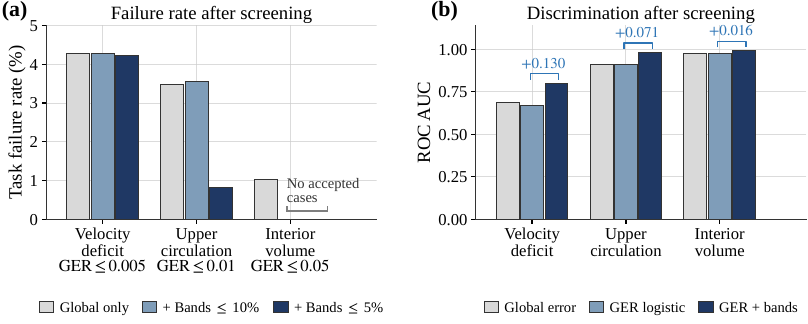}
\caption{Identification of task failures among reconstructions satisfying a global field-error cutoff. A task failure satisfies $E_J^{\rm rec}>0.02$. (a) Failure rates under the global cutoff alone and with an additional bound of $10\%$ or $5\%$ on every relative band error. The failure rate is undefined when no reconstructions are accepted. (b) Out-of-fold ROC AUC for the global error used directly as a score and for logistic models using the global error alone or together with the five band errors. The annotated gains are measured relative to the global-error-only logistic model. Cross-validation folds are grouped by snapshot for the cylinder wake and by trajectory for the radial dam break.}
\label{fig:F-09}
\end{figure}

Figure~\ref{fig:F-09}(a) compares three screening rules for each task. The first applies the indicated global field-error cutoff alone. The other two also require every relative band error to be at most $10\%$ or $5\%$, respectively. Each failure rate is computed over the reconstructions accepted by the corresponding rule. For velocity deficit, the rate remains near $4.3\%$ under all three rules. For upper circulation, the rate is $3.49\%$ under the global cutoff alone, rises slightly with the $10\%$ band bound, and falls to about $0.8\%$ with the $5\%$ bound. For interior water volume, the global cutoff alone gives a failure rate of $1.02\%$, and neither additional band bound leaves any accepted reconstructions. Supplementary Table~\ref{sup:tab:failure} gives the counts under the global cutoffs, and Supplementary Section~\ref{sup:sec:screening} describes the results under the additional band bounds.

Figure~\ref{fig:F-09}(b) compares three scores within the set accepted by the global cutoff for each task. We use the global error directly as a score and as the sole predictor in a baseline logistic regression model. The augmented model also includes the five band errors. As the score threshold varies, the ROC curve plots the proportion of task failures detected against the proportion of successful evaluations incorrectly flagged as failures. We summarize the curve by its area (ROC AUC). Relative to the baseline logistic model, adding the band errors increases the out-of-fold ROC AUC by $0.130$ for velocity deficit (from $0.672$ to $0.802$), $0.071$ for upper circulation, and $0.016$ for interior water volume (Supplementary Table~\ref{sup:tab:failure}).

When the global and band errors are both computed from streamwise velocity, the AUC gains are $0.088$ for velocity deficit and $0.016$ for upper circulation (Supplementary Table~\ref{sup:tab:control}). The gain for interior water volume is reported descriptively in the supplementary permutation analysis (Supplementary Section~\ref{sup:sec:permutation}). For velocity deficit, the band errors improve the ranking of task failures, while the failure rate under the fixed band bounds remains close to that under the global cutoff alone.

\section{Conclusions}

We developed a wavelet-based analysis to relate the scales required for evaluating physical quantities to the scales recoverable from sparse observations. In both flows, most reference-field energy is concentrated in the coarsest band, yet the scale requirements differ across quantities. Both dam-break integrals typically meet the prescribed tolerance with the coarsest band alone, while the wake tasks require finer details, up to all five bands for the enstrophy surrogate. Comparisons with exact POD projections show that the choice of reduced space and the accuracy of coefficient estimation can each limit the scales recovered from sparse observations.

Reference-field truncations identify the scales needed to compute a quantity within tolerance. In a sparse reconstruction, adding a band reduces the mean-squared task error only when its contribution offsets enough of the error already present at coarser scales. The velocity-deficit example shows that even a band taken directly from the reference field can increase task risk by reinforcing this residual. Scale selection for a given physical quantity should therefore account for both its reference-field requirements and the change in task error when a band is added to the reconstruction.

Future work will investigate how scale information derived offline from reference fields can inform the reconstruction of new flow states from sparse observations. This information could guide the retention of recovered bands and improve the prediction of quantities of interest.

\paragraph{Supplementary material}
The supplementary material appended to this article provides the experimental details, representation references, pairing rules, task-error identities, bandwise risk tables, and statistical grouping details.
\paragraph{Data and code}
The cylinder-wake data come from ETH Z\"urich CGL \citep{gunther2017}, and the radial dam-break data come from PDEBench (DaRUS, DOI: \href{https://doi.org/10.18419/darus-2986}{\nolinkurl{10.18419/darus-2986}}) \citep{takamoto2022}. Every reported value is produced by an experimental configuration, analysis script, and derived result file that are stored together in the project repository, and these materials are available on request.

\paragraph{Funding}
The National Natural Science Foundation of China supported this work (Grant No. U25A20200).
\paragraph{Declaration of competing interest}
The authors declare no competing interests.
\paragraph{Declaration of generative AI use}
During this work (2026), the authors used DeepSeek V4-Flash interactively to assist with code implementation and consistency checks, and ChatGPT for diagnostic checks, discussion of the experimental design and of the interpretation of the results, and editing of the manuscript for clarity. Both tools served as interactive assistants, and all numerical results, figures, tables and conclusions were produced and verified by the authors, who take full responsibility for the accuracy, integrity and originality of the work.

\clearpage
\pdfbookmark[1]{Supplementary material}{supp}
\begin{center}
{\Large\bfseries Supplementary material}\\[2pt]
{\small Scale recovery and physical task fidelity in flow-field reconstruction from sparse observations}
\end{center}
\vspace{1ex}

\setcounter{section}{0}
\renewcommand{\thesection}{S\arabic{section}}
\renewcommand{\theHsection}{S\arabic{section}}
\setcounter{figure}{0}
\renewcommand{\thefigure}{S\arabic{figure}}
\renewcommand{\theHfigure}{S\arabic{figure}}
\setcounter{table}{0}
\renewcommand{\thetable}{S\arabic{table}}
\renewcommand{\theHtable}{S\arabic{table}}
\setcounter{equation}{0}
\renewcommand{\theequation}{S\arabic{equation}}
\renewcommand{\theHequation}{S\arabic{equation}}

\input{supplement}

\end{document}

%% file: supplement.tex
This supplementary material documents the datasets, task normalization scales, POD representation references, and statistical procedures used in the main text. NC refers to the cylinder wake and RDB to the radial dam break. We use the definitions of $P_b$, $P_{\leq k}$, $E_b$, $\Sfull$, and $s_J$ introduced in the main text.

\section{Evaluation settings and statistical units}
\label{sup:sec:protocols}
\subsection{Data coverage and task scales}
The cylinder-wake budget study uses an $80\times160\times2$ near-wake field. The reference mean and POD basis are constructed from all 1501 snapshots. We use nested random layouts with $M\in\{10,15,20,30,50\}$ sensor locations. Each sensor measures both velocity components. The noise levels are $\sigma\in\{0,10^{-3},10^{-2},0.1\}$. Ridge and MLP retain 128 POD modes, while Gappy POD selects a rank from multiples of four subject to $r\leq2M$. MLP is trained with seeds $0,101,202$; each closed-form estimator produces one deterministic solution. Each sensor--noise configuration contributes 900 evaluation records for MLP and 300 for each closed-form estimator, giving 30\,000 records across the $5\times4$ grid. Table~\ref{sup:tab:protocol} summarizes the datasets and records used in each analysis.

Comparisons across estimators are matched by the original snapshot indices.

\begin{table}[H]
\caption{Evaluation settings used in the main text. For all-frame POD, the reference mean and basis are constructed from all 1501 NC snapshots. Each dedicated analysis uses its specified evaluation frames.}
\label{sup:tab:protocol}
\centering\small
\begin{tabular}{p{0.22\linewidth}p{0.29\linewidth}p{0.39\linewidth}}
\toprule
Analysis & Data and representation & Comparison scope\\
\midrule
Wake budget sweep & All-frame POD; 300 random test frames per arm & Three estimators; $5\times4$ budget grid; streamwise band errors\\
Reference scale requirements & NC: 1501 frames; RDB: 1010 frames & Five cumulative wavelet levels of the original fields; task tolerance $5\%$\\
POD representation reference & $r=16,32,64,128$ & Separate summaries for estimator evaluation frames and contiguous-block references\\
Task risk and marginal risk & All-frame POD; common set of 300 NC test frames & $M=10,20,30,50$, $\sigma=0,0.01$; seed 0 MLP; tasks recomputed at each level with frozen scales\\
Task-failure discrimination & Task-specific conditional acceptance sets; every second NC and every fifth RDB stored record & NC grouped by snapshot and 62-frame time block; RDB by trajectory\\
Contiguous holdout comparison & Mean and POD basis from training blocks only & $M=20,\sigma=0$; 300 inner test snapshots; separate representation-coverage evaluation\\
\bottomrule
\end{tabular}
\end{table}

For each task, the fixed normalization scale $s_J$ is the population standard deviation of $J$ over the 1201 NC snapshots outside the test set (4040 snapshots for RDB). It is computed once, from the seed-0 training and validation frames, and the same value is used for every training seed and every experimental configuration, so results from different seeds are directly comparable. The corresponding values appear in the main-text task table, which also defines the task operators and their regions. All evaluations use the same discrete operators and fixed normalization scales.

\subsection{Estimator implementations, training settings, and discrete conventions}
Table~\ref{sup:tab:config} lists the estimator configurations, training settings, RDB experiments, and discrete task operators. All three wake estimators use the same sensor masks. The closed-form estimators and seed-0 learned models are evaluated on the same 300 test snapshots; the other learned-model splits follow their training seeds. The RDB comparison includes linear regression and MLP.

\begin{table}[H]
\caption{Estimator configurations and discrete conventions. NC and RDB denote the cylinder wake and radial dam break, respectively; $\lambda$ denotes the Ridge penalty.}
\label{sup:tab:config}
\centering\footnotesize
\setlength{\tabcolsep}{3.5pt}
\begin{tabular}{p{0.16\linewidth}p{0.76\linewidth}}
\toprule Item & Setting\\\midrule
Reference data & NC: $80\times160\times2$, 1501 frames; RDB: $128\times128\times1$, 5050 frames (50 trajectories $\times$ 101 frames)\\
POD representation & Mean and rank-128 basis from all frames of each dataset (NC: 1501; RDB: 5050)\\
Sample split & Random snapshot split; training/validation/evaluation: NC 1081/120/300 frames, RDB 3636/404/1010 frames; training seeds control splitting, weight initialization, and data order; fixed files specify sensor masks\\
Sensors and noise & NC: nested random layouts, $M\in\{10,15,20,30,50\}$, two components per location ($2M$ scalars), $\sigma\in\{0,10^{-3},10^{-2},0.1\}$; RDB: nested radially expanding layouts, $M\in\{10,15,20,30,50\}$, one component, $\sigma\in\{0,10^{-2},0.1\}$\\
Ridge & Closed-form solution: observations and coefficients standardized separately using training frames; validation mean squared error selects $\lambda\in[10^{-8},10^{2}]$ from 21 logarithmic grid points; unpenalized intercept\\
Gappy POD & $\hat{\mathbf a}=(C_M\Phi_r)^{\dagger}(\mathbf y-C_M\bar{\mathbf q})$, Moore--Penrose pseudoinverse; rank selected on noise-free validation data from candidates between 4 and 128, subject to $r\leq2M$\\
MLP & NC input $2M$, RDB input $M$; hidden layers 256--256 (ReLU), 128 output coefficients; AdamW (learning rate $10^{-3}$, weight decay $10^{-4}$), batch size 64, at most 5000 epochs, early-stopping patience 30 epochs\\

RDB arms & \{linear regression, MLP\} $\times$ 5 sensor counts $\times$ 3 noise levels: 30 arms, 1010 frames per arm\\
Vorticity operator & $\omega=\partial_xv-\partial_yu$ with centered differences, first-order one-sided boundary differences, and grid spacing 1\\
Wake task regions & $\Omega_w$: rows 14--65, columns 18--156; upper circulation: rows 14--39, columns 18--156; velocity deficit and momentum flux: column $x=100$, rows 14--65\\
Dam-break task region & Rows 12--115, columns 13--114; $r_{ij}$ measured from the window center\\\bottomrule
\end{tabular}
\end{table}

For RDB, the linear estimator is an $M\to128$ map trained iteratively like the MLP; wake Ridge and Gappy POD are closed-form and deterministic. All learned estimators are trained on noise-free measurements; observation noise is introduced only at evaluation.

\subsection{Statistical hierarchy and temporal dependence}
Physical snapshots, training seeds, and sensor--noise configurations represent distinct levels of variation: flow state, model fitting, and observation conditions. The dominant wake period is 62.54 frames, and we use a block length of 62 frames, its integer part. A snapshot with original frame number $f$ belongs to block $\lfloor f/62\rfloor$. Time blocks are resampled as whole units. The 300 evaluation snapshots in the main single-arm comparison span 25 blocks.

Task-failure discrimination uses five folds grouped by snapshot, repeated with the same records grouped into the time blocks above. For RDB, the original global frame index $f$ identifies the trajectory as $\lfloor f/101\rfloor$, and all records from a trajectory remain in the same fold.

To account for temporal dependence, uncertainty intervals resample entire physical time blocks. Bandwise risk intervals use 2000 replicates (Section~\ref{sup:sec:marginal}) and task-failure discrimination uses 500 (Section~\ref{sup:sec:conditional}); each section states the corresponding statistical quantities.

\section{Budget grid and matched comparisons}
\label{sup:sec:grid}
\begin{figure}[H]
\centering
\includegraphics[width=0.90\linewidth]{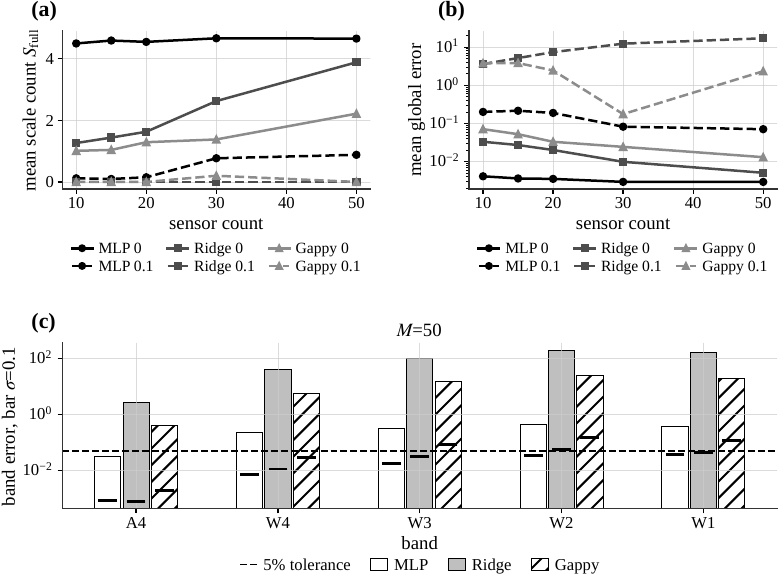}
\caption{Cylinder-wake sensor--noise grid. (a) Mean consecutive recovered-band count versus sensor count. (b) Global relative error versus sensor count. (c) Band errors at $M=50,\sigma=0.1$. Horizontal bars show the corresponding noise-free results, and the dashed line marks the $5\%$ band tolerance.}
\label{sup:fig:F-S02}
\end{figure}

Figure~\ref{sup:fig:F-S02} compares the three estimators across sensor counts and observation-noise levels. Each grid cell averages the corresponding test records, pooling three training seeds for learned estimators and using one deterministic result for each closed-form estimator. The full-state error $\GER_{\rm full}$ includes both velocity components; band errors and $\Sfull$ use streamwise velocity. Representative numerical results discussed in the main text are collected in Table~4 of the main text.

For the velocity-deficit comparison in main-text Figs.~\ref{fig:F-06} and~\ref{fig:F-07}, we select frame 71, whose full-state global relative error is the median for the reference configuration (Ridge, $M=50$, seed 0). We then compare noise-free reconstructions of this frame. Among candidate pairs whose global errors differ by at most $20\%$ in relative terms, we select the pair with the largest task-error difference. This procedure selects Ridge with 20 sensors (A) and Gappy POD with 50 sensors (B).

For the statistical comparison, we use a separate matching criterion with a $1\%$ tolerance. Each candidate pair consists of two reconstructions of the same snapshot with the same training seed. The two reconstructions differ in at least one of the estimator, sensor count, and noise level. We measure their relative global-error gap as
\[
\frac{|\GER^{A}-\GER^{B}|}{\max(\GER^{A},\GER^{B})}.
\]
The $1\%$ criterion yields 2667 candidate pairs. Of these, 344 ($12.9\%$) have different consecutive recovered-band counts. We then match reconstructions greedily in order of increasing global-error gap, using each reconstruction at most once. This gives 2205 matched pairs across 648 snapshots and 25 physical time blocks.

For each matched pair and task $J$, we define the difference $\delta_J=|E_J^A-E_J^B|$, where $E_J^A$ and $E_J^B$ are the task errors normalized by the same task scale $s_J$. Table~\ref{sup:tab:paired} reports the distribution of $\delta_J$ and the percentage of pairs for which exactly one member exceeds the normalized task-error tolerance of $0.02$.

\begin{table}[H]
\caption{Task-error differences for 2205 matched pairs with a relative global-error gap of at most $1\%$. The columns $q_{75}$ and $q_{90}$ give the 75th and 90th percentiles of $\delta_J$. Pass/fail discordance is the percentage of pairs in which exactly one reconstruction exceeds the normalized task-error tolerance of $0.02$. Brackets give the $95\%$ block-bootstrap confidence interval in percent.}
\label{sup:tab:paired}
\centering\small
\begin{tabular}{lrrrrr}
\toprule
Task & Median $\delta_J$ & $q_{75}$ & $q_{90}$ & Pass/fail discordance & $\delta_J>0.02$ \\
\midrule
Velocity deficit      & 0.030 & 0.204 & 1.28 & $22.8\%$ $[20.7,24.9]$ & $58\%$ \\
Upper circulation     & 0.023 & 0.171 & 1.05 & $16.8\%$ $[14.6,19.3]$ & $52\%$ \\
Flux-related integral & 0.030 & 0.225 & 1.42 & $19.5\%$ $[17.6,21.4]$ & $57\%$ \\
Enstrophy surrogate   & 0.060 & 0.729 & 8.35 & $20.3\%$ $[17.9,22.8]$ & $70\%$ \\
\bottomrule
\end{tabular}
\end{table}

\section{Conditional task failure and discrimination evaluation}
\label{sup:sec:conditional}

\subsection{Screening rules and task failure counts}
\label{sup:sec:screening}

A reconstruction is classified as a task failure if $E_J^{\rm rec}>0.02$. For each task, we select the smallest global field-error cutoff from $\{0.005,0.010,0.020,0.050\}$ that retains at least 200 records and includes both successful and failed evaluations. Table~\ref{sup:tab:failure} reports the counts under these cutoffs: no upper-circulation record accepted at $0.005$ fails the task, the $0.010$ cutoff admits 69 of 1976, and interior water volume admits 45 of 4413 at $0.050$.

Two further rules require every relative band error $E_b$ to be at most $0.10$ or $0.05$. For velocity deficit and upper circulation the counts become 55/1284 and 69/1942 under the $0.10$ bound, and 49/1160 and 11/1321 under the $0.05$ bound. No volume record survives either bound, so the conditional failure rate is undefined there.

\subsection{ROC AUC and component-selection controls}

Within each set accepted by the global cutoff, we compare three scores for identifying task failures. The first uses the global error directly. The baseline logistic model uses $\GER_{\rm full}$ as its sole predictor, and the augmented model adds the five relative band errors. The band errors are computed from streamwise velocity for the cylinder wake (NC) and from water depth for the radial dam break (RDB).

Both logistic models use $L_2$ regularization with $C=1$ and at most 2000 iterations. Each predictor is the logarithm of the corresponding relative error after flooring it at $10^{-12}$. The five folds are grouped by physical snapshot for NC and by trajectory for RDB. All records from the same physical unit remain in the same fold across reconstruction configurations. The logistic-model AUCs in Table~\ref{sup:tab:failure} are computed from pooled out-of-fold predictions. Cutoff selection and classifier evaluation use the same records, so the reported AUCs characterize discrimination within the selected acceptance sets.

The grouped five-fold protocol requires at least ten failures overall and at least two per fold. The acceptance set for the enstrophy surrogate contains only two failures. For this task, we report the conditional failure count in Table~\ref{sup:tab:units} and assess accuracy through the reference truncation errors and task risks.

\begin{table}[H]
\caption{Conditional task-failure counts, rates, and grouped five-fold ROC AUCs under the selected global cutoffs. The task tolerance is $0.02s_J$. Here $N_+/N$ is the number of failures divided by the number of accepted records. Global is the AUC obtained using the global error directly as a score. Base and Bands are the AUCs of the baseline and augmented logistic models, respectively, and $\Delta$ is Bands minus Base.}
\label{sup:tab:failure}
\centering\footnotesize
\setlength{\tabcolsep}{3.5pt}
\begin{tabular}{llrrrrrrr}
\toprule
Data & Task & GER cutoff & $N_+/N$ & Fail rate (\%) & Global & Base & Bands & $\Delta$\\
\midrule
NC & Velocity deficit & 0.005 & 55/1285 & 4.28 & 0.689 & 0.672 & 0.802 & 0.130\\
NC & Upper circulation & 0.010 & 69/1976 & 3.49 & 0.913 & 0.911 & 0.982 & 0.071\\
RDB & Interior water volume & 0.050 & 45/4413 & 1.02 & 0.977 & 0.976 & 0.992 & 0.016\\
\bottomrule
\end{tabular}
\end{table}

For the wake, $\GER_{\rm full}$ includes both velocity components, while the five band errors describe streamwise velocity. To assess the contribution of the band errors using the same velocity component in both models, we repeat the comparison with $\GER_u$ as the global predictor. The acceptance sets, cross-validation folds, and classifier settings are held fixed. For RDB, the global and band errors both describe water depth.

Replacing the full-state global error by its streamwise counterpart raises the baseline AUC from $0.672$ to $0.707$ for velocity deficit and from $0.911$ to $0.966$ for upper circulation; adding the band errors then gives $0.088$ and $0.016$ (Table~\ref{sup:tab:control}).

\begin{table}[H]
\caption{Component-selection controls for cylinder-wake task-failure discrimination. AUCs are computed from grouped five-fold out-of-fold predictions. The component gain is the increase from replacing $\GER_{\rm full}$ with $\GER_u$ in the baseline model. The band gain is the further increase from adding the five band errors to the $\GER_u$ baseline. The $95\%$ intervals for the band gain are based on 500 bootstrap draws that resample 25 physical time blocks.}
\label{sup:tab:control}
\centering\small
\begin{tabular}{lrrrrrl}
\toprule
Task & $\GER_{\rm full}$ & $\GER_u$ & $\GER_u$+bands & Component gain & Band gain & $95\%$ interval\\
\midrule
Velocity deficit & 0.672 & 0.707 & 0.795 & $+0.036$ & $+0.088$ & $[0.054,0.112]$\\
Upper circulation & 0.911 & 0.966 & 0.982 & $+0.055$ & $+0.016$ & $[0.009,0.026]$\\
\bottomrule
\end{tabular}
\end{table}

\subsection{Permutation tests and sensitivity to fold grouping}
\label{sup:sec:permutation}

To assess the observed AUC gains, we permute the failure labels within each physical unit and repeat the same grouped five-fold comparison for each of 200 permutations. The resulting null distributions are based on the acceptance sets in Table~\ref{sup:tab:failure}. For velocity deficit, the observed gain of $0.130$ exceeds the null 95th percentile of $0.084$ ($p\approx0.005$). For upper circulation, the observed gain of $0.071$ exceeds the null 95th percentile of $0.062$ ($p\approx0.01$). For interior water volume, the observed gain of $0.016$ lies within its null distribution and is reported descriptively.

Table~\ref{sup:tab:units} shows how failures are distributed across physical units. Since a single snapshot or trajectory can contribute records under several estimator or observation configurations, we report the number of units containing at least one failure and the maximum number of failures within a single unit. To assess sensitivity to temporal dependence in the wake, we also group the cross-validation folds by time block. Under this grouping, the AUC gains over the full-state baseline are $0.125$ for velocity deficit and $0.072$ for upper circulation. The gains after controlling for the velocity component are $0.082$ and $0.017$, respectively. The relative ordering of the two tasks is preserved under both comparisons.

\begin{table}[H]
\caption{Distribution of task-failure records within conditional acceptance sets. Physical units are distinct snapshots for NC and original trajectories for RDB.}
\label{sup:tab:units}
\centering\small
\begin{tabular}{llrrrr}
\toprule
Data & Task & Positives & Accepted units & Positive units & Max./unit\\
\midrule
NC & Velocity deficit & 55 & 369 & 51 & 2\\
NC & Upper circulation & 69 & 398 & 65 & 2\\
NC & Enstrophy surrogate & 2 & 369 & 2 & 1\\
RDB & Interior water volume & 45 & 50 & 27 & 4\\
\bottomrule
\end{tabular}
\end{table}

\section{Linear attribution and marginal task gains}
\label{sup:sec:attribution}

\subsection{Bandwise task risks}
\label{sup:sec:marginal}

The reference- and reconstructed-field truncation analyses use the same 300 test snapshots and correspond to Fig.~\ref{fig:F-10} of the main text. When all five bands are retained, the reconstructed-field risks agree with the risks evaluated directly on the complete reconstructed fields, with relative differences below $1.9\times10^{-6}$, which connects the cumulative-band calculation to the full-field evaluation. At $k=5$ the reference truncation reproduces its original task value, whereas the reconstructed field retains the estimator's full-field error, so the two endpoints separate the effect of scale truncation from that of reconstruction.

Table~\ref{sup:tab:bandrisk} lists the two curves for the four wake tasks and each step's risk reduction. For velocity deficit at $W_2$, reference risk falls from $5.4\times10^{-5}$ to $1.9\times10^{-6}$ while reconstructed risk rises from $4.5\times10^{-4}$ to $5.2\times10^{-4}$. The corresponding marginal-gain interval $[-1.3\times10^{-4},-2.6\times10^{-5}]$ comes from 2000 block-bootstrap resamples of the per-frame series, with whole physical time blocks fixed by $\lfloor f/62\rfloor$ on the original frame index as in Section~\ref{sup:sec:protocols}; the 300 test snapshots span 25 blocks. The final step gives $[-2.1\times10^{-5},-5.4\times10^{-6}]$. Moving-block resampling over consecutive records gives $[-1.2\times10^{-4},-2.4\times10^{-5}]$ and $[-1.7\times10^{-5},-6.7\times10^{-6}]$; both schemes place the intervals below zero. With all five bands retained, the reconstructed task risks range from $1.9\times10^{-4}$ for circulation to $3.2\times10^{-3}$ for enstrophy.

\begin{table}[H]
\caption{Reference-field and reconstructed-field task risk at each cumulative band, for the seed-0 MLP configuration with $M=50$ and $\sigma=0$ on the 300 test snapshots. ``Change'' is the reduction of that curve relative to the previous level, so a negative value means the risk increased. Risks are normalized by the square of the fixed task scale, $s_J^2$, of the corresponding task.}
\label{sup:tab:bandrisk}
\centering\footnotesize\setlength{\tabcolsep}{4pt}
\begin{tabular}{llrrrr}
\toprule Task & Bands retained & $R_J^{\rm ref}$ & $R_J^{\rm rec}$ & Ref.\ change & Rec.\ change\\\midrule
Velocity deficit & $A_4$ & $1.395\!\times\!10^{-2}$ & $1.667\!\times\!10^{-2}$ & --- & ---\\
 & $A_4{+}W_4$ & $5.849\!\times\!10^{-4}$ & $1.462\!\times\!10^{-3}$ & $95.8\%$ & $91.2\%$\\
 & $A_4{+}W_4{+}W_3$ & $5.358\!\times\!10^{-5}$ & $4.475\!\times\!10^{-4}$ & $90.8\%$ & $69.4\%$\\
 & $A_4{+}\cdots{+}W_2$ & $1.875\!\times\!10^{-6}$ & $5.218\!\times\!10^{-4}$ & $96.5\%$ & $-16.6\%$\\
 & all five & $0$ & $5.351\!\times\!10^{-4}$ & $100\%$ & $-2.5\%$\\\midrule
Upper circulation & $A_4$ & $2.904\!\times\!10^{0}$ & $2.887\!\times\!10^{0}$ & --- & ---\\
 & $A_4{+}W_4$ & $2.538\!\times\!10^{-1}$ & $2.621\!\times\!10^{-1}$ & $91.3\%$ & $90.9\%$\\
 & $A_4{+}W_4{+}W_3$ & $2.407\!\times\!10^{-2}$ & $2.667\!\times\!10^{-2}$ & $90.5\%$ & $89.8\%$\\
 & $A_4{+}\cdots{+}W_2$ & $9.193\!\times\!10^{-5}$ & $3.348\!\times\!10^{-4}$ & $99.6\%$ & $98.7\%$\\
 & all five & $0$ & $1.862\!\times\!10^{-4}$ & $100\%$ & $44.4\%$\\\midrule
Flux-related integral & $A_4$ & $2.048\!\times\!10^{0}$ & $2.053\!\times\!10^{0}$ & --- & ---\\
 & $A_4{+}W_4$ & $2.281\!\times\!10^{-1}$ & $2.267\!\times\!10^{-1}$ & $88.9\%$ & $89.0\%$\\
 & $A_4{+}W_4{+}W_3$ & $3.193\!\times\!10^{-2}$ & $3.582\!\times\!10^{-2}$ & $86.0\%$ & $84.2\%$\\
 & $A_4{+}\cdots{+}W_2$ & $9.238\!\times\!10^{-4}$ & $2.014\!\times\!10^{-3}$ & $97.1\%$ & $94.4\%$\\
 & all five & $0$ & $6.509\!\times\!10^{-4}$ & $100\%$ & $67.7\%$\\\midrule
Enstrophy surrogate & $A_4$ & $2.950\!\times\!10^{1}$ & $2.942\!\times\!10^{1}$ & --- & ---\\
 & $A_4{+}W_4$ & $1.806\!\times\!10^{0}$ & $1.790\!\times\!10^{0}$ & $93.9\%$ & $93.9\%$\\
 & $A_4{+}W_4{+}W_3$ & $2.936\!\times\!10^{-1}$ & $2.941\!\times\!10^{-1}$ & $83.7\%$ & $83.6\%$\\
 & $A_4{+}\cdots{+}W_2$ & $1.857\!\times\!10^{-1}$ & $1.878\!\times\!10^{-1}$ & $36.8\%$ & $36.2\%$\\
 & all five & $0$ & $3.225\!\times\!10^{-3}$ & $100\%$ & $98.3\%$\\\bottomrule
\end{tabular}
\end{table}

\subsection{Marginal-risk decomposition}

Table~\ref{sup:tab:mechanism} evaluates the marginal-risk identity in Eq.~\eqref{eq:gaininteraction} of the main text on the same reconstructions and test snapshots as the cumulative risk curves. The bands are retained
in the order $A_4,W_4,W_3,W_2,W_1$. We write $G=\Delta R_J^{\rm rec}(k)=C-Q$ for the decrease in task risk upon adding the next band. All expectations are empirical averages over the test snapshots.

\begin{table}[H]
\caption{Per-band balance of the marginal task risk at $M=50$, $\sigma=0$ (seed 0, 300 test frames). Adding $W_2$ corresponds to retaining four bands instead of three. Positive and negative values of $G=C-Q$ indicate a risk reduction and a risk increase, respectively. Values are rounded independently.}
\label{sup:tab:mechanism}
\centering\small
\begin{tabular}{llrrr}
\toprule
Task & Band added & $C$ & $Q$ & $G$\\
\midrule
Velocity deficit & $W_4$ & $+2.59\times10^{-2}$ & $+1.07\times10^{-2}$ & $+1.52\times10^{-2}$\\
 & $W_3$ & $+1.83\times10^{-3}$ & $+8.14\times10^{-4}$ & $+1.01\times10^{-3}$\\
 & $W_2$ & $-2.78\times10^{-5}$ & $+4.64\times10^{-5}$ & $-7.43\times10^{-5}$\\
 & $W_1$ & $-1.16\times10^{-5}$ & $+1.70\times10^{-6}$ & $-1.33\times10^{-5}$\\
\midrule
Upper circulation & $W_4$ & $+7.39$ & $+4.77$ & $+2.63$\\
 & $W_3$ & $+3.65\times10^{-1}$ & $+1.30\times10^{-1}$ & $+2.35\times10^{-1}$\\
 & $W_2$ & $+5.06\times10^{-2}$ & $+2.42\times10^{-2}$ & $+2.63\times10^{-2}$\\
 & $W_1$ & $+2.43\times10^{-4}$ & $+9.45\times10^{-5}$ & $+1.49\times10^{-4}$\\
\midrule
Flux-related integral & $W_4$ & $+2.88$ & $+1.05$ & $+1.83$\\
 & $W_3$ & $+6.26\times10^{-1}$ & $+4.35\times10^{-1}$ & $+1.91\times10^{-1}$\\
 & $W_2$ & $+5.66\times10^{-2}$ & $+2.28\times10^{-2}$ & $+3.38\times10^{-2}$\\
 & $W_1$ & $+2.31\times10^{-3}$ & $+9.51\times10^{-4}$ & $+1.36\times10^{-3}$\\
\midrule
Enstrophy surrogate & $W_4$ & $+4.56\times10^{1}$ & $+1.80\times10^{1}$ & $+2.76\times10^{1}$\\
 & $W_3$ & $+2.20$ & $+7.05\times10^{-1}$ & $+1.50$\\
 & $W_2$ & $+1.28\times10^{-1}$ & $+2.21\times10^{-2}$ & $+1.06\times10^{-1}$\\
 & $W_1$ & $+3.68\times10^{-1}$ & $+1.83\times10^{-1}$ & $+1.85\times10^{-1}$\\
\bottomrule
\end{tabular}
\end{table}

For the two linear wake tasks, write the increment for the added band as $d_{k+1}=a_b+c_b$, where $a_b=\langle \boldsymbol{g}_J,P_b\boldsymbol{q}\rangle$ is the contribution from the reference band and $c_b$ is the signed band-error contribution defined in Eq.~\eqref{eq:attribution} of the main text. Substitution into the marginal-risk identity gives
\begin{align*}
C &= C_{\rm ref}+C_{\rm err},
& C_{\rm ref} &=-\frac{2\mathbb E[r_ka_b]}{s_J^2},
& C_{\rm err} &=-\frac{2\mathbb E[r_kc_b]}{s_J^2},\\
Q &= Q_{\rm ref}+Q_{\rm err}+Q_{\rm cross},
& Q_{\rm ref} &=\frac{\mathbb E[a_b^2]}{s_J^2},
& Q_{\rm err} &=\frac{\mathbb E[c_b^2]}{s_J^2},
\end{align*}
where $Q_{\rm cross}=2\mathbb E[a_bc_b]/s_J^2$. Replacing only the added band with its reference counterpart leaves the pre-addition residual $r_k$ fixed and changes the increment to $a_b$. The resulting marginal gain is $G_{\rm exact}=C_{\rm ref}-Q_{\rm ref}$.

\begin{table}[H]
\caption{Decomposition of the marginal-risk balance for the $W_2$ and $W_1$ additions in the two linear wake tasks, using the configuration in Table~\ref{sup:tab:mechanism}. The gains $G$ and $G_{\rm exact}$ use the reconstructed and reference-field bands, respectively, at the same pre-addition residual. Values are rounded independently.}
\label{sup:tab:split}
\centering\footnotesize\setlength{\tabcolsep}{1.4pt}
\begin{tabular}{llrrrrrrr}
\toprule
Task & Band added & $C_{\rm ref}$ & $C_{\rm err}$ & $Q_{\rm ref}$ & $Q_{\rm err}$ & $Q_{\rm cross}$ & $G$ & $G_{\rm exact}$\\
\midrule
Velocity deficit & $W_2$ & $-2.55\!\times\!10^{-5}$ & $-2.30\!\times\!10^{-6}$ & $+4.30\!\times\!10^{-5}$ & $+2.36\!\times\!10^{-6}$ & $+1.03\!\times\!10^{-6}$ & $-7.43\!\times\!10^{-5}$ & $-6.86\!\times\!10^{-5}$\\
 & $W_1$ & $-1.26\!\times\!10^{-5}$ & $+1.05\!\times\!10^{-6}$ & $+1.88\!\times\!10^{-6}$ & $+3.03\!\times\!10^{-7}$ & $-4.74\!\times\!10^{-7}$ & $-1.33\!\times\!10^{-5}$ & $-1.45\!\times\!10^{-5}$\\
\midrule
Upper circulation & $W_2$ & $+5.06\!\times\!10^{-2}$ & $-4.03\!\times\!10^{-5}$ & $+2.43\!\times\!10^{-2}$ & $+1.65\!\times\!10^{-6}$ & $-4.32\!\times\!10^{-5}$ & $+2.63\!\times\!10^{-2}$ & $+2.63\!\times\!10^{-2}$\\
 & $W_1$ & $+2.35\!\times\!10^{-4}$ & $+8.17\!\times\!10^{-6}$ & $+9.19\!\times\!10^{-5}$ & $+1.92\!\times\!10^{-7}$ & $+2.38\!\times\!10^{-6}$ & $+1.49\!\times\!10^{-4}$ & $+1.43\!\times\!10^{-4}$\\
\bottomrule
\end{tabular}
\end{table}

At the $W_2$ addition, $|C_{\rm err}|$ is about $9\%$ of $|C_{\rm ref}|$ for velocity deficit and less than $0.1\%$ for upper circulation. Replacing the added band by its reference-field counterpart preserves the sign of the marginal gain for both tasks. For velocity deficit, $C_{\rm ref}<0$ and $Q_{\rm ref}>0$, so both terms contribute to the risk increase at the fixed pre-addition residual. For upper circulation, $C_{\rm ref}>Q_{\rm ref}$, so the reference-band increment reduces the risk. The signs are also preserved for the $W_1$ addition (Table~\ref{sup:tab:split}).

\begin{table}[H]
\caption{Marginal-risk balance for velocity deficit at the $W_2$ addition under four observation conditions, using the same estimator and seed. The terms $C$, $Q$, and $G=C-Q$ follow Eq.~\eqref{eq:gaininteraction} of the main text. Values are rounded independently.}
\label{sup:tab:mconfig}
\centering\small
\begin{tabular}{lrrr}
\toprule
Configuration & $C$ & $Q$ & $G$\\
\midrule
$M=10$, $\sigma=0$ & $+1.92\times10^{-4}$ & $+3.93\times10^{-5}$ & $+1.52\times10^{-4}$\\
$M=30$, $\sigma=0$ & $+6.24\times10^{-5}$ & $+4.08\times10^{-5}$ & $+2.16\times10^{-5}$\\
$M=50$, $\sigma=0$ & $-2.78\times10^{-5}$ & $+4.64\times10^{-5}$ & $-7.43\times10^{-5}$\\
$M=50$, $\sigma=0.01$ & $-9.47\times10^{-5}$ & $+4.70\times10^{-5}$ & $-1.42\times10^{-4}$\\
\bottomrule
\end{tabular}
\end{table}

The effect of adding $W_2$ on velocity-deficit risk depends on the observation condition (Table~\ref{sup:tab:mconfig}). Across the four conditions, $Q$ ranges from $3.93\times10^{-5}$ to $4.70\times10^{-5}$. At $\sigma=0$, $C$ exceeds $Q$ for $M=10$ and $M=30$ and falls below $Q$ for $M=50$, reversing the sign of $G$. At $M=50$ and $\sigma=0.01$, $C$ is more negative and the risk increase is larger. For upper circulation, all four band additions reduce risk in the configuration reported in Table~\ref{sup:tab:mechanism}.

\section{Sensitivity to evaluation settings}
\label{sup:sec:sensitivity}

\begin{figure}[tbp]
\centering
\includegraphics[width=\linewidth]{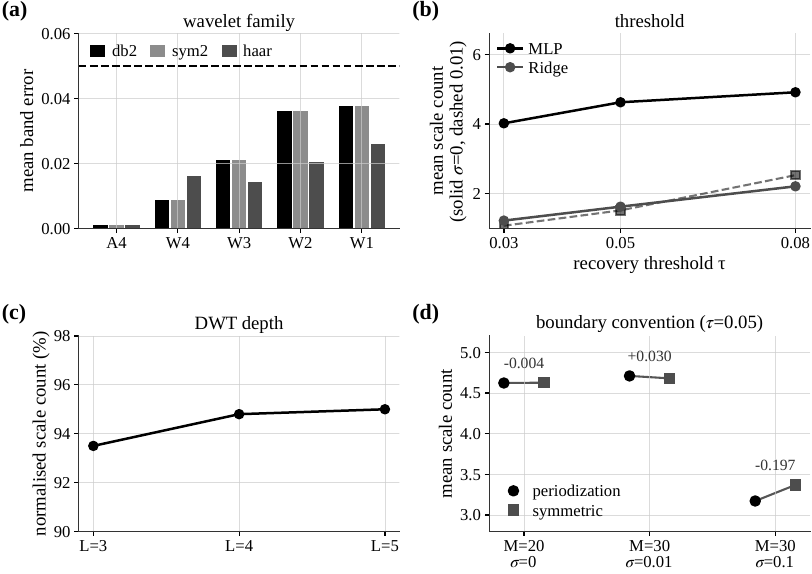}
\caption{Sensitivity of scale evaluation to analysis settings. (a) Band errors with different wavelet families. (b) Consecutive recovered-band counts at different tolerances. (c) Normalized recovered-band count for decomposition depths $L=3,4,5$, divided by the number of bands at that depth; the count uses the per-band errors of the reconstructed field, the definition used throughout the paper. (d) Counts with periodization and symmetric boundary extension. Each panel examines one parameter choice.}
\label{sup:fig:F-S03}
\end{figure}

We examine sensitivity to the wavelet family, error tolerance, decomposition depth, and boundary treatment by recomputing band errors and consecutive recovered-band counts on the same reconstruction records. The four-level db2 transform with periodization serves as the reference in each comparison. Figure~\ref{sup:fig:F-S03} summarizes the results.

The wavelet family, tolerance, and decomposition depth change the numerical band errors and recovered-band counts, and boundary extension affects fine-scale responses near the outlet, so we keep the transform and boundary convention fixed in the main comparisons. Across the five nested sensor-layout families the mean $\GER$ at a fixed budget varies by less than a factor of two without noise and more widely with noise. In the POD-rank scan $r=100,128,150$ the mean recovered-band count changes by at most 0.21 bands (median 0.00), which provides an additional check on representation sensitivity.

\section{Task-operator identities and consistency checks}
\label{sup:sec:identities}

\subsection{Exact structure of the wake task errors}
With centered differences the curl of one cell enters the sum of its left
neighbour and leaves the sum of its right neighbour, so every interior term
cancels and the velocity values on and immediately outside the four edges of the
rectangle survive:
\begin{equation}
\begin{aligned}
\sum_{\Omega}\left(D_xv-D_yu\right)
&=\tfrac12\sum_{y=14}^{39}\left[v(157,y)+v(156,y)-v(18,y)-v(17,y)\right]\\
&\quad-\tfrac12\sum_{x=18}^{156}\left[u(x,40)+u(x,39)-u(x,14)-u(x,13)\right].
\end{aligned}
\end{equation}
The right-hand side reproduces the direct sum on all 1501 reference snapshots.
The two horizontal edges supply the streamwise velocity and the two vertical
edges the transverse velocity, so the discrete circulation is decided by the
velocity near the boundary of the integration region.

\subsection{Boundary extension, the full domain, and the solid body}
\label{sup:sec:boundary}
Periodization joins columns 159 and 0 of the cropped field; task windows reach column 156, and centered-difference circulation also uses column 157. Repeating all 1501 reference truncations with symmetric, reflect, zero, and constant extensions, and again on the original 640-column grid, leaves the median stopping levels of all four tasks unchanged, and the full-grid test preserves both stopping levels for every velocity-deficit, circulation, and flux snapshot and for 1500 of 1501 enstrophy snapshots. Individual flux stopping levels are the most sensitive to the extension, agreeing with periodization in about a third of the snapshots. About one quarter of the wake $W_1$ energy lies in the eight rightmost columns of the cropped field, and the near-wake task region covers five of them, so the per-snapshot results include the effect of the periodized outlet.

The cylinder occupies rows 36--43 and columns 36--44, and the rows 39--40 edge of the circulation rectangle crosses it. Removing that body segment from the truncation error while keeping the original task baseline and $s_J$ leaves both median levels at 4, with 96.9\% and 99.1\% of snapshots retaining their first-passing and stable levels. Masking the body instead defines a different operator: with the solid cells excluded from the vorticity integral, circulation's median level drops to 3 while enstrophy's stays at 5, retained by 98.5\% of snapshots or 99.5\% with a one-cell halo. The two treatments are therefore not interchangeable.

\begin{table}[H]
\caption{Boundary and solid-body consistency checks. Upper panel: stopping levels
of the wake tasks under five wavelet boundary extensions (the four non-baseline
modes share the same median, so one column carries it), the fraction of the
1501 snapshots whose level equals the periodization result, and the fraction
that equals the crop result when the analysis runs again on the full
640-column source grid. Lower panel: the solid body inside the wake windows.
Write $c_e$ for the contribution of edge $e$ of the circulation rectangle to the
task difference $\Delta J$ at one level of one snapshot; the four contributions
add up to $\Delta J$ exactly. The edge at rows 39 and 40 carries
$c_{39/40}$, of which $c_{\rm body}$ is the part in columns 36--44. The two
share rows are
$f_{39/40}(k)=\mathbb{E}\lvert c_{39/40}(k)\rvert/\mathbb{E}\sum_e\lvert c_e(k)\rvert$
and
$f_{\rm body}(k)=\mathbb{E}\lvert c_{\rm body}(k)\rvert/\mathbb{E}\sum_e\lvert c_e(k)\rvert$,
with the expectation taken over snapshots, so they measure absolute
contributions of each edge. Removing the body edge
contribution subtracts $c_{\rm body}$ from the truncation error and re-applies
the original stopping criterion with the unchanged reference task value and
normalization; masking the body sets the vorticity inside it to zero, which
defines a different functional.
Circulation truncation error is in units of $s_J$ at each truncation level.}
\label{sup:tab:boundary}
\centering\small
\begin{minipage}{\linewidth}
\centering
\begin{tabular}{lrrrrr}
\toprule
& \multicolumn{2}{c}{Stopping level} & \multicolumn{2}{c}{Same level as periodization} & Full\\
\cmidrule(lr){2-3}\cmidrule(lr){4-5}\cmidrule(lr){6-6}
Task & $k_{\rm first}$ & $k_{\rm stable}$ & first & stable & first / stable\\
\midrule
Velocity deficit & $2$ & $2$ & $0.87$--$0.88$ & $0.87$--$0.88$ & $1.000$ / $1.000$\\
Upper circulation & $4$ & $4$ & $0.56$--$0.68$ & $0.60$--$0.77$ & $1.000$ / $1.000$\\
Flux-related integral & $3$ & $3$ & $0.31$--$0.35$ & $0.51$--$0.54$ & $1.000$ / $1.000$\\
Enstrophy surrogate & $5$ & $5$ & $0.96$--$0.96$ & $1.00$--$1.00$ & $0.999$ / $1.000$\\
\bottomrule
\end{tabular}
\end{minipage}

\vspace{6pt}
\begin{minipage}{\linewidth}
\centering
\footnotesize
\begin{tabular}{lr}
\toprule
Quantity & Value\\
\midrule
Share of the edge sum on the rows 39--40 edge, levels 1--4 & $0.92/0.85/0.95/0.31$\\
Share of the edge sum in the body columns (x = 36--44, rows 39--40) & $0.15/0.23/0.17/0.16$\\
Mean circulation truncation error per level, in $s_J$ & $1.662/0.478/0.154/0.008$\\
Same, body edge contribution removed & $1.372/0.346/0.127/0.008$\\
Circulation $k_{\rm first}$ / $k_{\rm stable}$, as is & $4$ / $4$\\
Same, body edge contribution removed & $4$ / $4$\\
Snapshots keeping the as-is first / stable level & $0.969$ / $0.991$\\
Body share of the window enstrophy, mean/median/$q_{95}$ & $0.8$ / $0.7$ / $0.9$\%\\
Body share on the worst single frame & $20$\%\\
Body plus one-cell halo, mean share & $8.5$\%\\
Enstrophy level, body masked / halo masked & $5$ / $5$\\
Snapshots keeping the as-is enstrophy level, body / halo masked & $0.985$ / $0.995$\\
Circulation level, body masked / halo masked & $3$ / $4$\\
\bottomrule
\end{tabular}
\end{minipage}
\end{table}

\subsection{Both velocity components in the band errors}
Band errors and band counts are defined on the streamwise velocity, which is what
the scale analysis of the reference fields uses; the vorticity tasks depend on
both components. Table~\ref{sup:tab:components} extends the analysis to the
transverse component, on the same test records. The rank-128 projection keeps
five consecutive bands in both components, with a finest-band error of $0.0069$
for $u$ and $0.0141$ for $v$. In the configurations of
Table~\ref{sup:tab:components} the estimators inherit that ordering: transverse
band errors are roughly twice the streamwise ones, and the consecutive count
within the tolerance is lower by about one band ($4.62$ against $3.81$ for MLP at
$M=20$, $1.63$ against $0.79$ for Ridge at $M=20$).

\begin{table}[H]
\caption{Relative band errors and consecutive band counts of the streamwise and
transverse components at $\tau=0.05$ and $\sigma=0$. The projection row is the
exact rank-128 projection of the test snapshots; the estimator rows come from one
seed-0 run per arm at the sensor count shown.}
\label{sup:tab:components}
\centering\footnotesize
\setlength{\tabcolsep}{4pt}
\begin{tabular}{lrrrrrrrrrr}
\toprule
& \multicolumn{4}{c}{Streamwise $u$} & & \multicolumn{4}{c}{Transverse $v$} & \\
\cmidrule(lr){2-5}\cmidrule(lr){7-10}
Arm & $W_4$ & $W_3$ & $W_2$ & $W_1$ & count & $W_4$ & $W_3$ & $W_2$ & $W_1$ & count\\
\midrule
Rank-128 projection & $0.0010$ & $0.0022$ & $0.0052$ & $0.0069$ & $5.00$ & $0.0019$ & $0.0037$ & $0.0099$ & $0.0141$ & $5.00$\\
\midrule
MLP, $M=20$ & $0.0089$ & $0.0212$ & $0.0362$ & $0.0376$ & $4.62$ & $0.0177$ & $0.0358$ & $0.0589$ & $0.0584$ & $3.81$\\
MLP, $M=50$ & $0.0074$ & $0.0184$ & $0.0354$ & $0.0370$ & $4.64$ & $0.0148$ & $0.0346$ & $0.0603$ & $0.0632$ & $3.75$\\
Ridge, $M=20$ & $0.0521$ & $0.1121$ & $0.1492$ & $0.1131$ & $1.63$ & $0.1593$ & $0.2411$ & $0.2743$ & $0.1876$ & $0.79$\\
Gappy POD, $M=50$ & $0.0288$ & $0.0865$ & $0.1527$ & $0.1236$ & $2.22$ & $0.0745$ & $0.1806$ & $0.2914$ & $0.2281$ & $1.47$\\
\bottomrule
\end{tabular}
\end{table}